\documentclass[aps,prx,10pt,twocolumn,superscriptaddress,nofootinbib,longbibliography]{revtex4-2}

\usepackage{amssymb,amsfonts}
\usepackage{graphicx}
\usepackage{xcolor}
\usepackage{microtype}
\usepackage{hyperref}

\usepackage{mathtools}
\IfFileExists{mleftright.sty}{%
  \usepackage{mleftright}%
  \mleftright
}{}

\DeclarePairedDelimiter\bra{\langle}{\vert}
\DeclarePairedDelimiter\ket{\vert}{\rangle}
\DeclarePairedDelimiterX\braket[2]{\langle}{\rangle}{#1\delimsize\vert#2}
\DeclarePairedDelimiterX\ketbra[2]{\vert}{\vert}{#1\delimsize\rangle\delimsize\langle#2}

\DeclareMathOperator{\tr}{Tr}
\DeclareMathOperator{\supp}{supp}

\usepackage{dsfont}
\newcommand{\id}{\mathds{1}}
\newcommand{\Ecal}{\mathcal{E}}
\newcommand{\Kcal}{\mathcal{K}}
\newcommand{\Mcal}{\mathcal{M}}
\newcommand{\CFR}{C_{\mathrm{FR}}}
\newcommand{\Dmax}{D_{\max}}
\newcommand{\GP}{\mathbf{GP}}
\newcommand{\DB}{\mathbf{DB}}
\newcommand{\tchoi}{\mathsf{Ch}_\Gamma}
\newcommand{\Ch}{\mathsf{Ch}}
\newcommand{\F}{\mathbb{F}}

\usepackage{amsthm}
\newtheorem{theorem}{Theorem}
\newtheorem{lemma}{Lemma}
\newtheorem{proposition}{Proposition}

\begin{document}

\title{Pricing the arrow of time in thermal processes}

\author{Gaetano Sammartino}
\email{gaetano.sammartino@sns.it}
\affiliation{Scuola Normale Superiore, 56126 Pisa, Italy}

\author{Kyrylo Simonov}
\affiliation{Fakult\"at f\"ur Mathematik, Universit\"at Wien, Oskar-Morgenstern-Platz 1, 1090 Vienna, Austria}

\author{Vittorio Giovannetti}
\affiliation{Scuola Normale Superiore, 56126 Pisa, Italy}
\affiliation{NEST and Istituto Nanoscienze-CNR, 56126 Pisa, Italy}

\author{Vasco Cavina}
\affiliation{Scuola Normale Superiore, 56126 Pisa, Italy}

\date{\today}

\begin{abstract}
Even when a process preserves the Gibbs state, two successive configurations can occur more often in one order than in the other, and this preference gives the process an arrow of time. Here we determine what a battery must supply to create this arrow through a single interaction that obeys detailed balance and therefore favours neither direction. We show that a population imbalance between two equal-energy battery states suffices to implement any Gibbs-preserving quantum channel exactly on every input. The minimum population ratio is the largest factor by which a single measurement outcome can favour the channel over its time reverse. We apply our results to a molecular motor and to a spin precessing in the field of a magnet. For the motor, the required population imbalance depends only on the ratio of forward to backward step probabilities, while for the spin a magnet of uncertain orientation can itself serve as an optimal battery.
\end{abstract}

\maketitle

\section{Introduction}\label{sec:intro}
To drive a system in contact with its heat bath out of equilibrium, we must supply a resource. Consider, for example, a memory with two equal-energy states, \(\ket{0}\) and \(\ket{1}\). At equilibrium the two states are equiprobable. Resetting the memory to \(\ket{0}\) prepares a known bit and, in the absence of side information, costs work~\cite{landauer61,rio11,dahlsten11,aberg13}. If the reset were free, we could draw work from a single heat bath as we returned the bit to equilibrium, then reset it and repeat the cycle.

\begin{figure}[b]
  \centering
  \includegraphics[trim=28 99 5 90,clip,width=\columnwidth]{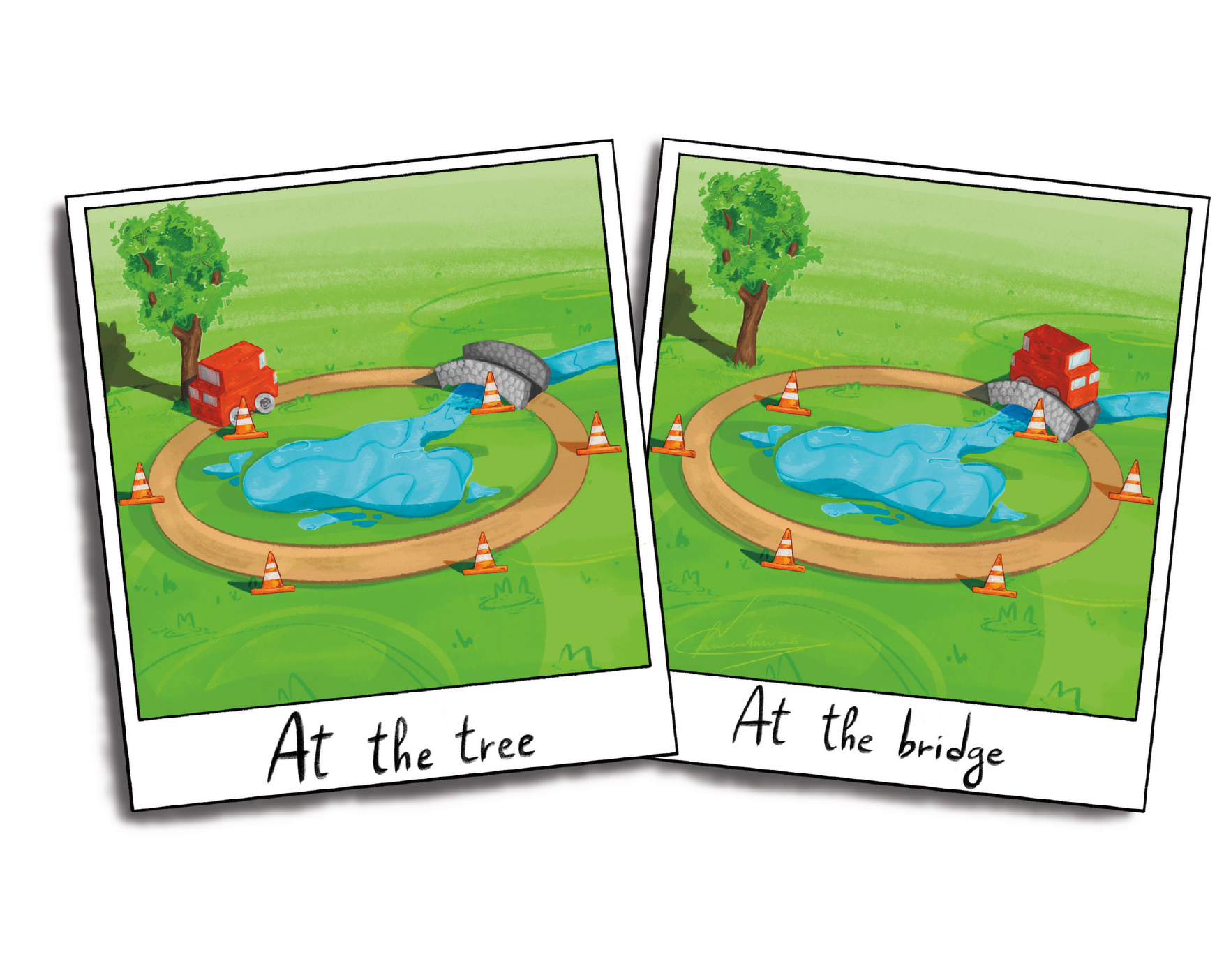}
  \caption{\textbf{Which photo came first?}
  A toy car hops between neighbouring sites (traffic cones) on a ring and, at stationarity, visits all sites equally often. The two photos were taken one step apart and shuffled. If the car steps clockwise three times as often as anticlockwise, the tree photo has a three-in-four chance of having come first.}
  \label{fig:photoorder}
\end{figure}

\begin{figure*}[t]
  \centering
    \sbox0{\includegraphics[trim=18 19 15 56,clip,width=0.42\textwidth]{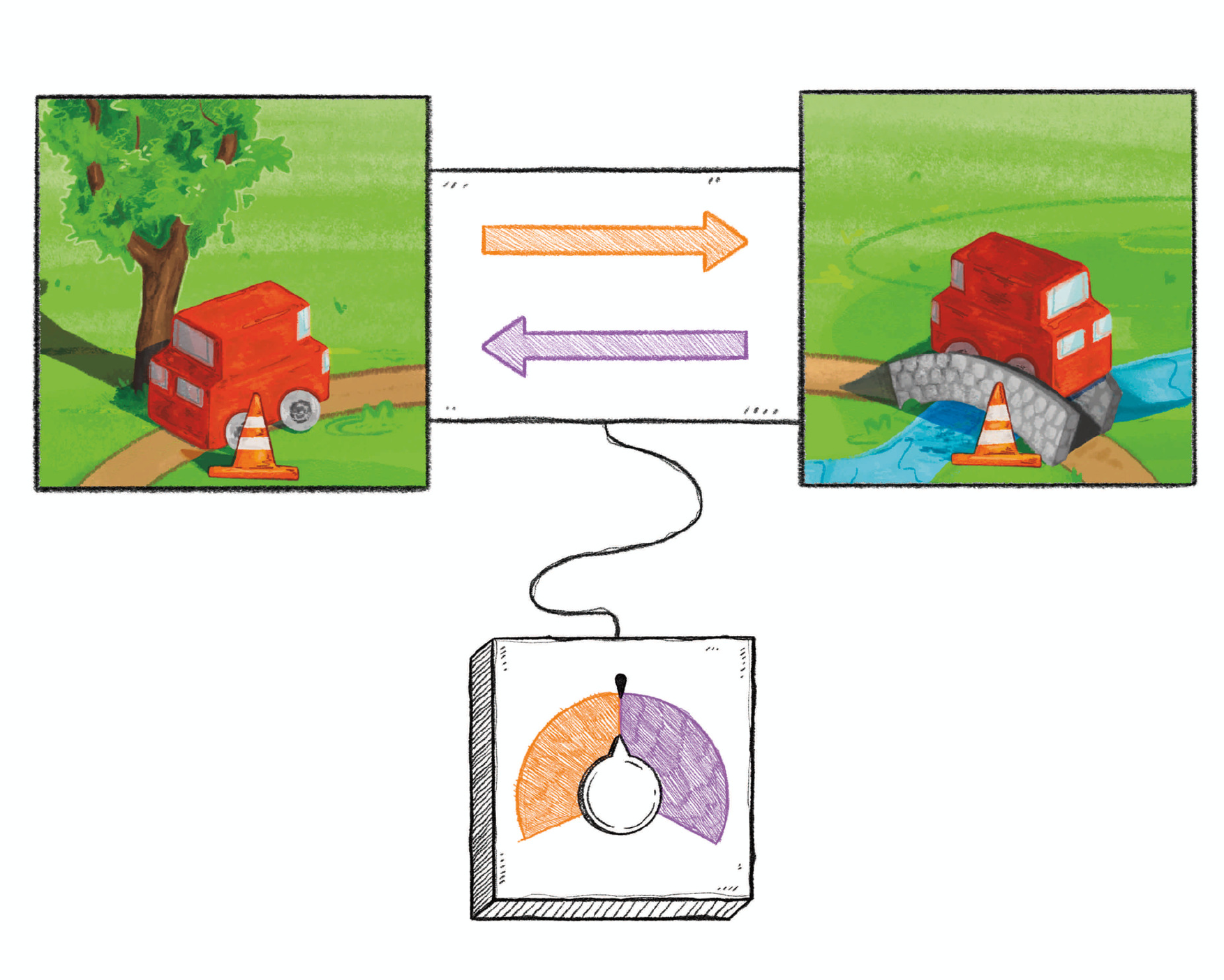}}%
  \usebox0\llap{\makebox[\wd0][l]{\raisebox{1.5ex}{\small(a)}}}\hspace{0.06\textwidth}%
  \sbox0{\includegraphics[trim=18 19 15 56,clip,width=0.42\textwidth]{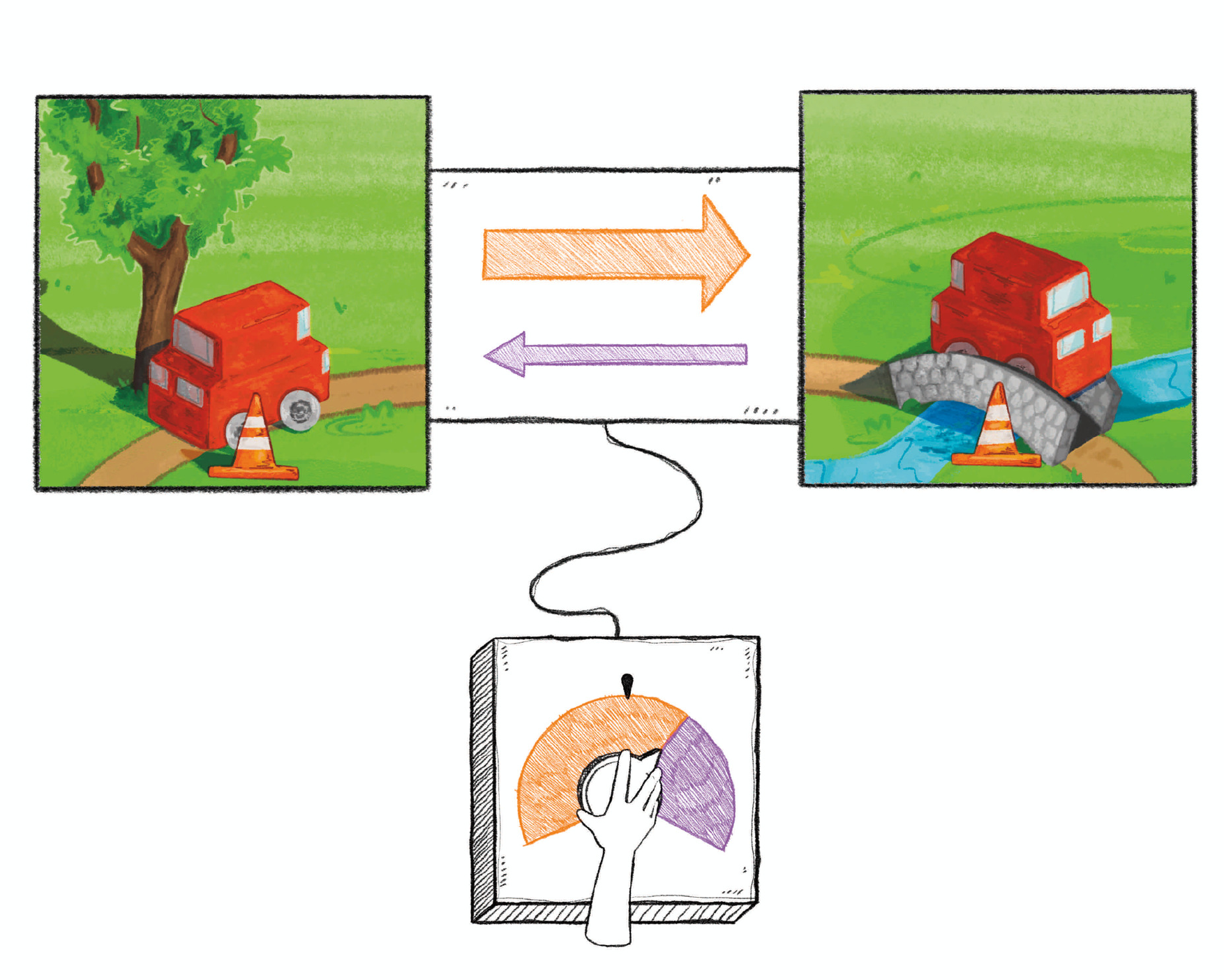}}%
  \usebox0\llap{\makebox[\wd0][l]{\raisebox{1.5ex}{\small(b)}}}
  \caption{\textbf{How much bias must the battery supply?} An engineer wants to reproduce the three-to-one step odds of Fig.~\ref{fig:photoorder} by coupling the car once to a battery. Their joint dynamics must obey detailed balance. The dial shows the populations of the battery's two states, each of which favours the step of its colour. (a) With the battery at equilibrium, the car crosses from tree to bridge as often as from bridge to tree. (b) Biasing the battery favours the step from tree to bridge, introducing a preferred direction in time.}
  \label{fig:engineer}
\end{figure*}

More generally, a resource theory specifies which operations are free and asks what additional resources we need to perform a given task~\cite{chitambar19}. For a system in contact with a heat bath, one choice is to allow an energy-conserving unitary interaction with the bath in its Gibbs state and then discard the bath~\cite{janzing00,horodecki03,horodecki13,brandao15a,gour15,goold16,lostaglio19}. The channels we can realise this way are called \emph{thermal operations}, and each preserves the Gibbs state of the system at the bath temperature~\cite{janzing00,horodecki13,brandao13,skrzypczyk14}. A more permissive model takes all \emph{Gibbs-preserving} (GP) channels to be free~\cite{faist15a}.

In the GP model, work can be supplied by an information battery, a register of degenerate qubits whose purity we can consume~\cite{faist15,faist18,chiribella22}. In the example above, we can reset the memory from any initial state by swapping it with a single battery qubit prepared in \(\ket{0}\). A GP channel is free in this model, so we can apply it without drawing on the battery.

A GP channel leaves the equilibrium probabilities unchanged, yet a transition between two configurations can occur more often in one direction than in the other, which gives the process an arrow of time. A stronger requirement rules this out: a process obeys \emph{detailed balance} when it equals its own time reverse~\cite{agarwal73,kossakowski77,fagnola10}, so that at equilibrium every transition occurs as often as its reverse. Any energy-conserving, microreversible interaction with an equilibrium bath induces detailed-balanced dynamics on the system~\cite{alhambra18}. Breaking detailed balance while preserving the Gibbs state is therefore a subtler departure from equilibrium, which the GP model does not price and which we treat here as a resource of its own.

Consider, for instance, a toy car hopping between neighbouring sites on a circular track, three times as likely to step clockwise as anticlockwise from every site. Since the sites have equal energies, the uniform distribution of positions is the Gibbs state, and every step preserves it, but the preference becomes visible when we measure the position twice, before and after a step. Suppose we take two photographs at stationarity and shuffle them (Fig.~\ref{fig:photoorder}). If one shows the car at the tree and the other at the bridge, one site clockwise from the tree, the tree photograph is three times as likely to have come first.

We show how to reproduce these odds by coupling the car to a battery through an interaction that has no arrow of time of its own (Fig.~\ref{fig:engineer}). Since the interaction obeys detailed balance, if the battery were at equilibrium the car would cross from the tree to the bridge as often as it crosses back~\cite{schnakenberg76,zia07,seifert12}. The preference must therefore come from how we prepare the battery. For the car, it suffices to prepare one of two equal-energy battery states three times as often as the other. We ask whether a smaller population imbalance would suffice and, more generally, how large an imbalance is needed to implement an arbitrary GP channel.
Our first result is that a single degenerate qubit suffices to implement every GP channel starting from a suitable detailed-balanced interaction (Sec.~\ref{sec:results}).

We prove that the minimum population ratio between the levels of the qubit equals the largest factor by which a single measurement outcome can favour the channel over its time reverse.
For the car, the three-to-one odds for the order of the photographs in Fig.~\ref{fig:photoorder} require a population ratio of at least three.
Given this, we quantify the resource supplied by the battery through its \emph{bias}, the logarithm of the ratio of its two populations, and identify the minimum bias required to implement a GP channel with the max-relative entropy between the channel and its time reverse.
Notice that our results concern the pricing of the direction of the arrow of time, rather than the magnitude of the underlying irreversibility. This distinction is reflected in the different measures employed. While conventional approaches quantify the degree of irreversibility through entropy production, which is closely related to relative entropy \cite{parrondo09,roldan10,roldan15,dressel17,garcia-pintos26a}, we quantify time-reversal symmetry breaking through the largest such factor.

Turning to more realistic examples, in Sec.~\ref{sec:motor} we use the measured odds of forward and backward steps to estimate the cost of reproducing the motion of kinesin, a molecular motor that walks along a microtubule one step at a time. Considering a quantum setting, we study a spin precessing in the magnetic field generated by a magnet of uncertain orientation and find that the magnet itself can serve as an optimal battery (Sec.~\ref{sec:spin}).

Section~\ref{sec:setup} defines the time reverse of a channel, called there its physical reverse, which exchanges input and output and also changes the sign of momenta and spins. Section~\ref{sec:results} proves the lower bound and constructs a qubit battery that attains it. Section~\ref{sec:example} distinguishes two ways in which this battery can act and applies them to the two examples. Section~\ref{sec:copies} treats many uses at finite accuracy, where the mean entropy production reappears as a threshold on the error exponent, and Sec.~\ref{sec:consequences} shows how to measure the cost with the device running forward and how to bound the scores of reversed tasks.

\section{Setup}\label{sec:setup}

\subsection{Gibbs-preserving channels}

We consider a $d$-level system with Hamiltonian $H=\sum_n E_n\ket n\!\bra n$, where the energy values $E_n$ are finite and, unless stated otherwise, possibly degenerate. At inverse temperature $\beta$ its Gibbs state is $\Gamma=e^{-\beta H}/Z$, with populations $\gamma_n>0$.
A quantum channel (completely positive, trace-preserving linear map) $\Ecal$ acting on the system is Gibbs preserving if
\begin{equation}
    \Ecal(\Gamma) = \Gamma,
\end{equation}
and we denote the set of these channels by $\GP$.

It is possible to build a non-GP channel on a system $S$ by acting with a GP channel on the compound of $S$ and a register $A$, if we invest suitable resources in the latter. Faist and Renner~\cite{faist18} price a channel that is not GP with an \textit{information battery}, a register $A$ of $m$ degenerate qubits, so that $\Gamma_A=\id/2^m$, prepared in a state $\pi_r=P_r/r$ that is maximally mixed on the subspace identified by a rank-$r$ projector $P_r$. A GP channel $\Mcal$ on $S\otimes A$ implements a generic channel $\Ecal$ on $S$ if, for some ranks $r$ and $r'$, we have
\begin{equation}\label{eq:infobattery}
  \Mcal(\rho\otimes\pi_r)=\Ecal(\rho)\otimes\pi_{r'}\qquad\text{for all }\rho .
\end{equation}
During the protocol the battery loses $\log_2(r'/r)$ pure qubits, and given the presence of a single bath at temperature $T$, this loss can be compensated by an investment of reversible work $k_BT\log 2$ per qubit~\cite{faist18}. The least work cost of implementing $\Ecal$, in units of $k_BT$, is~\cite{faist18,chiribella22}
\begin{equation}\label{eq:cfr}
  \CFR(\Ecal)\coloneqq\inf\log\frac{r'}{r}=\Dmax(\Ecal(\Gamma)\|\Gamma),
\end{equation}
where the infimum runs over all $m$, $r$, $r'$ and GP channels $\Mcal$ that satisfy Eq.~\eqref{eq:infobattery}, $\log$ is the natural logarithm,
and $\Dmax$ is
the \textit{max-relative entropy}
\begin{equation}\label{eq:dmax}
  \Dmax(\rho\|\sigma)
  \coloneqq \log\bigl\lVert
    \sigma^{-1/2}\rho\,\sigma^{-1/2}
  \bigr\rVert_{\infty}.
\end{equation}
Equation~\eqref{eq:dmax} applies when $\supp\rho\subseteq\supp\sigma$, with the inverse taken on the support of $\sigma$.

The cost $\CFR$ depends on the channel only through its action on one input, the Gibbs state, so it vanishes for every GP channel. Gibbs preservation fixes the total probability of arriving at each level, but not the level from which the system arrives. At equilibrium, transitions from $n$ to $m$ can therefore be more frequent than transitions from $m$ to $n$, provided that transitions involving other levels make up the difference, as in the three-level ring of App.~\ref{sec:ring}. This imbalance gives the process a direction in time, and $\CFR$ does not depend on it. To quantify it we compare the channel with its time reverse, which requires a description that retains the transitions between levels and, for a quantum channel, the action on coherences as well. The Choi--Jamio\l{}kowski isomorphism gives us such a representation.

\subsection{The physical reverse of a channel}

The reverse of a channel describes the same experiment at equilibrium seen in a film played backwards. Two distinct operations enter its definition. \emph{Retrodiction} exchanges input and output, by inferring the initial state of the system from the final one. \emph{Time reversal} acts on the state at a single instant and changes the sign of quantities such as momentum and spin. Neither is enough by itself, because retrodiction does not change those signs and time reversal does not exchange input and output. We call the channel obtained by combining the two the \emph{physical reverse}. It is the time reverse referred to in the Introduction. To define it for a quantum channel, we first represent the channel by a state that records input and output together. Taking the physical reverse then becomes a symmetry operation on this state, and a channel obeys detailed balance when the operation leaves the state unchanged.

We represent a linear map $\Ecal: \mathcal{L}(\mathcal{H}_{\rm in}) \rightarrow \mathcal{L}(\mathcal{H}_{\rm out})$ by applying it to one half of a purification of the Gibbs state,
\begin{equation}\label{eq:tchoi}
    \begin{aligned}
        \tchoi(\Ecal) &=(\Ecal\otimes\mathrm{id}) \big( \ket{\Psi_\Gamma}\!\bra{\Psi_\Gamma}\big), \\
        \ket{\Psi_\Gamma} &= \sum_n\sqrt{\gamma_n}\,\ket n\ket n,
    \end{aligned}
\end{equation}
where $\mathrm{id}$ is the identity map on a reference system whose Hilbert space is a copy of the input space. The two factors of $\tchoi(\Ecal)$ correspond to the output and the reference, respectively. For a channel the resulting operator is a density matrix, the \emph{Choi state of $\Ecal$ at $\Gamma$}. An analogous definition appears in the detailed-balance literature as the state of elementary transitions~\cite{duvenhage25}, as a Gibbs-weighted Choi operator~\cite{milz26}, and as the state associated with a channel at a reference state~\cite{bolanos-servin13}. It differs from the ordinary Choi operator $J(\Ecal)$ by the invertible congruence $\tchoi=(\id\otimes\Gamma^{1/2})J(\id\otimes\Gamma^{1/2})$, so $\Ecal\mapsto\tchoi(\Ecal)$ is again an isomorphism. In this representation $\Ecal$ is completely positive if and only if $\tchoi\ge0$. Its two marginals encode trace preservation, \(\tr_{\mathrm{out}}\tchoi=\Gamma\), and Gibbs preservation, \(\tr_{\mathrm{ref}}\tchoi=\Ecal(\Gamma)=\Gamma\).

Measuring the reference of $\ket{\Psi_\Gamma}$ in the chosen energy eigenbasis gives $n$ with probability $\gamma_n$ and prepares $\ket n$ on the system. The probability of subsequently finding the output in $\ket m$ is $P(m|n)=\bra m\Ecal(\ket n\!\bra n)\ket m$. Thus the diagonal entries of the Choi state in this product basis are the joint probabilities $\Pi_{m,n}=\gamma_nP(m|n)$ of initial and final levels.
The off-diagonal entries are coherences in the same basis. They describe how the channel transforms coherences between levels and how it converts them to and from populations. We call a channel \emph{classical} in this basis if all of them vanish.

We can now construct the physical reverse of a channel, which corresponds to a symmetry operation on the Choi state just introduced (Proposition~\ref{prop:thetarev}). We begin with retrodiction and leave aside for the moment the quantities that change sign. Suppose that we prepare the system in the Gibbs state, apply a classical GP channel and record the initial level $n$ and the final level $m$. In the film played backwards $m$ comes first, so the reverse process must take $m$ to $n$ with the probability that the initial level was $n$, given that the final level is $m$. Inferring an earlier state from a later observation in this way requires a prior state for the input~\cite{petz88, crooks08, alhambra17, buscemi21}. We take the Gibbs state as prior, because a GP channel preserves it and the process and its reverse then both start from equilibrium. Bayes' rule gives the reverse transition probabilities $Q(n|m)=\gamma_nP(m|n)/\gamma_m$. For a quantum channel, retrodiction with the same prior is given by the \emph{Kubo--Martin--Schwinger (KMS) dual}~\cite{duvenhage25},
\begin{equation}\label{eq:kms}
  \hat\Ecal(X)=\Gamma^{1/2}\,\Ecal^\dagger\big(\Gamma^{-1/2}X\Gamma^{-1/2}\big)\,\Gamma^{1/2},
\end{equation}
where $\Ecal^\dagger$ is the Hilbert--Schmidt adjoint of $\Ecal$. Equation~\eqref{eq:kms} defines $\hat\Ecal$ for any channel $\Ecal$. It is trace preserving if and only if $\Ecal\in\GP$, in which case it coincides with the Petz recovery map. For a classical GP channel its transition probabilities are the $Q(n|m)$ above.

The KMS dual exchanges input and output, but it does not reverse the motion. In the film played backwards, a particle that moved to the right with momentum $p$ moves to the left with momentum $-p$, and every spin is flipped~\cite{manzano15,fagnola10}. Without this change of sign, even free evolution under $H$ would in general differ from its own reverse, because retrodiction alone turns $e^{-iHt}$ into $e^{iHt}$. We therefore combine retrodiction with time reversal, which we represent by an antiunitary \(\Theta\). Its action on operators is the conjugate-linear map \(\mathrm{Ad}_{\Theta}(X)=\Theta X\Theta^{-1}\). We call $\Theta$ \emph{admissible} if $\Theta H\Theta^{-1}=H$ and $\Theta^2=\pm\id$. The sign $-1$ is that of Kramers time reversal (App.~\ref{app:theta}). Acting by antiunitary conjugation on the input and output of the KMS dual gives the physical reverse~\cite{manzano15},
\begin{equation}\label{eq:physicalreverse}
  \Ecal^{\Theta}
  = \mathrm{Ad}_{\Theta}\circ\hat\Ecal\circ\mathrm{Ad}_{\Theta^{-1}}.
\end{equation}
Suppose that free evolution takes $\ket\psi$ to $\ket\phi$ in a time $t$. In the film played backwards the system starts in $\Theta\ket\phi$, evolves under the same $H$ for the same time and reaches $\Theta\ket\psi$, since $\Theta$ preserves $H$ and conjugates $i$ to $-i$. Free evolution is therefore its own physical reverse~\cite{manzano15} (App.~\ref{sec:tworeversals}).

Let $K$ denote complex conjugation in the energy eigenbasis of Eq.~\eqref{eq:tchoi}. In this basis, \(\overline{X}\) denotes the entrywise complex conjugate of \(X\), and \(X^{T}\) denotes its transpose. Every antiunitary $\Theta$ can be written as $\Theta=VK$, since $V=\Theta K$ is unitary. For a maximally mixed Gibbs state $\Gamma = \id/d$ and \(\Theta=K\), Eq.~\eqref{eq:physicalreverse} reduces to the transpose of a bistochastic channel, one of the forms of time reversal studied in Refs.~\cite{chiribella21a,chiribella22a}. On Choi states, taking the physical reverse exchanges the output with the reference and applies to each a unitary fixed by $\Theta$.

\begin{proposition}\label{prop:thetarev}
Let $\Theta=VK$ be any antiunitary preserving $\Gamma$ and define $\Ecal^\Theta$ by Eq.~\eqref{eq:physicalreverse}. For every Hermiticity-preserving linear map $\Ecal$,
\begin{equation}\label{eq:rtheta}
  \tchoi(\Ecal^\Theta)=\mathcal V\F\,\tchoi(\Ecal)\,\F\mathcal V^\dagger\eqqcolon \tchoi(\Ecal)^R,
  \qquad \mathcal V=V\otimes\overline{V},
\end{equation}
where $\F$ swaps output and reference. The physical reverse of a GP channel is GP. Furthermore, if $\Theta^2=\pm\id$, then $R$ is an involution.
\end{proposition}

From here on we fix an admissible \(\Theta\) and write \(R\) for the action of channel reversal on Choi states. For a composite system $AB$, we require each local observable to transform as it does on its own subsystem. We therefore take $\Theta_{AB}=\Theta_A\otimes\Theta_B$.

When $\Theta^2=+\id$ we can choose an energy eigenbasis in which $\Theta=K$ (App.~\ref{app:theta}). The reversal is then the swap, $\tchoi^R=\F\tchoi\F$~\cite{bolanos-servin13,duvenhage25}, whereas retrodiction alone gives $\F\tchoi^T\F$. The two agree on classical channels and can differ on coherences. In the classical formulas we take every level to be unchanged by time reversal, unless stated otherwise. A jump $n\to m$ then reverses to $m\to n$, and $\Pi^R=\Pi^T$. If time reversal exchanges two levels, as it exchanges the orientations of a spin, each of them is replaced by its partner in the reversed jump.

\subsection{Detailed balance}

A channel is \emph{detailed balanced} if the experiment at equilibrium looks the same in a film played backwards, that is, if the channel equals its own physical reverse, $\Ecal=\Ecal^\Theta$ (an equivalent condition on channels is studied in Ref.~\cite{aberg18}). We denote the set of such channels by $\DB$. By Proposition~\ref{prop:thetarev}, this is an equality of Choi states,
\begin{equation}\label{eq:dbcrit}
  \Ecal\in\DB\iff\tchoi(\Ecal)=\tchoi(\Ecal)^R.
\end{equation}
For a classical channel whose levels are unchanged by time reversal, it reads $\gamma_nP(m|n)=\gamma_mP(n|m)$. Each transition then occurs as often as its reverse at equilibrium, and the net current between every pair of levels vanishes. Taking the partial trace over the output shows that detailed balance implies Gibbs preservation, $\DB\subseteq\GP$. The converse does not hold, as the toy car of Fig.~\ref{fig:photoorder} shows.

The same condition is used for Markovian dynamics in continuous time, described by a quantum Markov semigroup, a family of channels with $\Ecal_{t+s}=\Ecal_t\circ\Ecal_s$. When every $\Ecal_t$ equals its own physical reverse, the dynamics obeys standard quantum detailed balance with time reversal~\cite{agarwal73,fagnola10} (App.~\ref{sec:tworeversals}). Here we impose the condition on an individual channel.

Such a channel arises whenever the system interacts with an equilibrium bath through a unitary $U$ that conserves the total energy and is microreversible~\cite{alhambra18} (Proposition~\ref{prop:tomicrorev} in App.~\ref{app:theta}). Microreversibility means that if we reverse all momenta and spins after the interaction and let the same interaction act again, the system and bath return to their initial state with momenta and spins reversed, that is, $\Theta U\Theta^{-1}=U^\dagger$ for $\Theta=\Theta_S\otimes\Theta_E$. It holds whenever $U$ is the evolution for a fixed time under a time-independent total Hamiltonian that is even under time reversal.

When a channel breaks detailed balance, some outcome of a joint measurement on the output and reference is more likely for the channel than for its physical reverse. We choose one outcome of such a measurement, described by an operator $0\le T\le\id$. With the purified Gibbs state as input, this outcome occurs with probability $\tr[T\,\tchoi(\Ecal)]$ for the channel and $\tr[T\,\tchoi(\Ecal)^R]$ for its physical reverse. The ratio of these two probabilities depends on the measurement and on the outcome we have chosen. To obtain a property of the channel alone, we take the largest ratio over all joint measurements and all their outcomes. The \emph{time asymmetry} of the channel is the logarithm of this maximum, which is the max-relative entropy between the two Choi states (Proposition~\ref{prop:accuracy}),
\begin{equation}\label{eq:deltainf}
  \begin{aligned}
    \delta_{\max}(\Ecal)&\coloneqq\max_{T}\,\log\frac{\tr[T\,\tchoi(\Ecal)]}{\tr[T\,\tchoi(\Ecal)^R]}\\
    &=\Dmax\big(\tchoi(\Ecal)\,\big\|\,\tchoi(\Ecal)^R\big),
  \end{aligned}
\end{equation}
where $T$ runs over all outcomes with $\tr[T\,\tchoi(\Ecal)]>0$.
In Sec.~\ref{sec:results} we show that this is the cost of implementing a GP channel. Since the two Choi states have equal trace, the cost is zero if the channel is detailed balanced and positive otherwise. At infinite temperature, where GP channels are unital, $\delta_{\max}$ is the time-reversal monotone of Miyazaki \emph{et al.}~\cite{miyazaki26} built from the max-relative entropy. Equivalently, $\delta_{\max}(\Ecal)$ is the least $\lambda$ for which $\tchoi(\Ecal)\le e^{\lambda}\,\tchoi(\Ecal)^R$. If there is none, some outcome is possible for the channel and impossible for its reverse, and we set $\delta_{\max}(\Ecal)=+\infty$. More generally, we set $\Dmax(\rho\|\sigma)=+\infty$ when the support of $\rho$ is not contained in that of $\sigma$.

For a classical channel whose levels are unchanged by time reversal, the time asymmetry is the largest log-ratio between the probabilities of a jump and its reverse at equilibrium,
\begin{equation}\label{eq:deltaclass}
  \delta_{\max}(\Ecal)=\max_{m,n:\,\Pi_{m,n}>0}\,\log\frac{\gamma_n\,P(m|n)}{\gamma_m\,P(n|m)} .
\end{equation}
For the toy car, which steps clockwise three times as often as anticlockwise, it equals $\log3$. Table~\ref{tab:dictionary} collects the classical and quantum versions of these objects.

For a GP channel, no other joint input of the system and a reference gives a larger ratio of outcome probabilities than the purified Gibbs state (App.~\ref{app:productscores}). Outside $\GP$ the definition in Eq.~\eqref{eq:deltainf} still applies, although $\Ecal^\Theta$ is then a completely positive map that fails to preserve trace.

\begin{table}[t]
\caption{Classical and quantum versions of the objects of Sec.~\ref{sec:setup}. The classical column assumes that the Choi state is diagonal in the chosen energy basis and that time reversal fixes each level label.}
\label{tab:dictionary}
\begin{ruledtabular}
\begin{tabular}{lll}
 & classical & quantum \\
\hline
process & $P(m|n)$ & $\Ecal$ \\
process as a state & $\Pi_{m,n}=\gamma_nP(m|n)$ & $\tchoi(\Ecal)$ \\
physical reverse & $\Pi^T$ & $\tchoi(\Ecal)^R$ \\
detailed balance & $\Pi=\Pi^T$ & $\tchoi=\tchoi^R$ \\
$\delta_{\max}$ & $\Dmax(\Pi\|\Pi^T)$ & $\Dmax(\tchoi\|\tchoi^R)$ \\
\end{tabular}
\end{ruledtabular}
\end{table}

\section{The cost of breaking detailed balance}\label{sec:results}

What battery do we need to implement a GP channel when its joint interaction with the system obeys detailed balance? Such an interaction favours neither direction, so a channel that breaks detailed balance must draw its preference from a battery prepared out of equilibrium. We first bound how far from equilibrium any implementing battery must be. We then construct a battery with two equal-energy levels that attains the bound. The least population ratio that suffices to implement the channel equals the largest ratio between the probabilities of an outcome for the channel and for its physical reverse, over all joint measurements on the output and a reference.

\subsection{Detailed-balanced dynamics and a battery}

To implement $\Ecal$ we couple the system $S$ to a battery $A$ prepared in a state $\omega_A$. We allow one use of a joint channel at no cost, provided it obeys detailed balance. With Gibbs preservation as the only requirement, we could run any GP target directly on the system and leave the battery idle, since $\Ecal\otimes\mathrm{id}_A$ would then itself be a free joint channel. Under detailed balance, a battery at equilibrium can implement only detailed-balanced channels (Proposition~\ref{prop:converse}), so a target that breaks detailed balance needs a battery that is prepared out of equilibrium and takes part in the interaction. To specify detailed balance for the pair, we need the battery's Gibbs state $\Gamma_A$ and its admissible time reversal $\Theta_A$. A \emph{detailed-balanced dilation} of $\Ecal$ is a channel $\Mcal$ on $S\otimes A$, detailed balanced with respect to $\Gamma\otimes\Gamma_A$ and $\Theta\otimes\Theta_A$, such that
\begin{equation}\label{eq:dilation}
  \Ecal(\rho)=\tr_A\big[\Mcal(\rho\otimes\omega_A)\big]\qquad\text{for all }\rho ,
\end{equation}
and we say that the battery \emph{implements} $\Ecal$ if such a dilation exists. Unlike a Stinespring dilation, $\Mcal$ need not be unitary. The battery need not be at the temperature of the system, because the proofs in Secs.~\ref{sec:setup} and~\ref{sec:results} use $\Gamma$ and $\Gamma_A$ only as full-rank states that commute with the time reversals.

For a \emph{degenerate qubit battery} the two levels have the same energy, so $\Gamma_A=\id/2$. We allow any admissible time reversal $\Theta_A$. In an eigenbasis $\{\ket0,\ket1\}$ of the prepared state $\omega_A$, we write
\begin{equation}\label{eq:bit}
  \omega_A=\tfrac1{k+1}\,\mathrm{diag}(k,1),\qquad 1\le k\le\infty ,
\end{equation}
where we order the levels by decreasing population and $k=\infty$ denotes the pure-state limit. We call the logarithm of the population ratio, $\log k$, the battery's \emph{bias}.
The cost of a channel is the least bias of a degenerate qubit battery that implements it,
\begin{equation}\label{eq:cost}
  C(\Ecal)\coloneqq\inf\big\{\log k:\ \omega_A\text{ in Eq.~\eqref{eq:bit} implements }\Ecal\big\},
\end{equation}
where the infimum runs over $k$, over the admissible time reversals $\Theta_A$ and over the detailed-balanced dilations of Eq.~\eqref{eq:dilation}, with $C(\Ecal)=+\infty$ if no finite bias suffices to implement $\Ecal$. The cost thus measures the bias we must prepare in the battery before the interaction. We impose no condition on its final state, and in some implementations the battery retains its initial bias (Sec.~\ref{sec:spin}).

The following theorem holds in finite dimension for every admissible time reversal, including Kramers time reversal.

\begin{theorem}\label{thm:main}
Let $\Ecal$ be a quantum channel.
\begin{enumerate}
  \item[(i)] If an implementing battery satisfies $e^{-\ell_-}\Gamma_A\le\omega_A\le e^{\ell_+}\Gamma_A$ with $\ell_\pm$ finite, then $\ell_++\ell_-\ge\delta_{\max}(\Ecal)$.
  \item[(ii)] If $\Ecal$ is Gibbs preserving, a degenerate qubit battery with bias $\log k$ implements $\Ecal$ if and only if $\log k\ge\delta_{\max}(\Ecal)$.
\end{enumerate}
Hence, for every Gibbs-preserving channel,
\begin{equation}\label{eq:main}
    C(\Ecal) = \delta_{\max}(\Ecal) = \Dmax \big( \tchoi(\Ecal) \,\big\|\, \tchoi(\Ecal)^R \big),
\end{equation}
and a degenerate qubit battery attains the infimum.
\end{theorem}

The Faist--Renner cost vanishes on $\GP$, yet a motor that visits every site equally often still needs a biased battery to keep stepping clockwise more often than anticlockwise. To find the minimum bias, it suffices to compare the channel with its physical reverse. Classically, the cost is the largest log-ratio between a jump and its reverse [Eq.~\eqref{eq:deltaclass}]. At stationarity the log-ratio $\sigma(n\to m)\coloneqq\log[\gamma_nP(m|n)/\gamma_mP(n|m)]$ is the stochastic entropy production of the jump $n\to m$~\cite{roldan10,seifert12}, so the cost is the entropy production of the most irreversible jump, whereas the mean entropy production per use is the average of $\sigma$ over the forward process.

The two parts of Theorem~\ref{thm:main} are named as in information theory. In the \emph{converse} one proves that no protocol can do better than a given bound, and in the \emph{achievability} part one constructs a protocol that reaches it. Here the converse is the lower bound in (i). For achievability in (ii) we need Gibbs preservation, because the battery will choose between two directions of the process and the physical reverse of $\Ecal$ is a channel only if $\Ecal$ preserves the Gibbs state. For a degenerate qubit the bias alone then determines whether the battery can implement the channel, as the number of clean qubits does for an information battery in Ref.~\cite{faist18}. For a qubit with an energy gap, it also matters which of the two levels is overpopulated (App.~\ref{app:samecharge}).

\subsection{Proof: Converse}

Consider first a classical system and battery whose level labels are fixed by time reversal. At equilibrium the probability of a joint transition \((n,a)\to(m,b)\) is
\begin{equation}
  [\Pi_{SA}]_{(m,b),(n,a)}
  = \gamma_{n}\gamma^{A}_{a}\,M\bigl((m,b)\mid(n,a)\bigr).
\end{equation}
Detailed balance makes this transition as likely as its reverse, so \(\Pi_{SA}=\Pi_{SA}^{T}\). Preparing the battery in \(\omega_{A}\) multiplies the probability of each joint transition by \(r_{a}=\omega_{a}/\gamma^{A}_{a}\), where \(a\) is its initial battery level. Summing over the battery levels gives the joint probability \(\Pi_{m,n}\) of the jump \(n\to m\), in the first line below. For the reverse jump \(m\to n\) we sum over the transitions \((m,b)\to(n,a)\), whose initial battery level is \(b\), and then use the symmetry of \(\Pi_{SA}\). This gives the second line:
\begin{align}\label{eq:classconverse}
  \Pi_{m,n} &= \sum_{a,b} [\Pi_{SA}]_{(m,b),(n,a)}\,r_{a}, \nonumber\\
  \Pi_{n,m} &= \sum_{a,b} [\Pi_{SA}]_{(m,b),(n,a)}\,r_{b}.
\end{align}
At equilibrium, both sums contain the same joint probabilities $[\Pi_{SA}]_{(m,b),(n,a)}$. In the first sum each of them is multiplied by at most $r_{\max}=\max_a r_a$, and in the second by at least $r_{\min}=\min_a r_a$. The ratio $\Pi_{m,n}/\Pi_{n,m}$ between the probability of a jump $n\to m$ and that of its reverse $m\to n$ is therefore at most $r_{\max}/r_{\min}$ whenever $r_{\min}>0$. The quantum argument uses the corresponding operator inequalities. The factors $e^{\ell_+}$ and $e^{-\ell_-}$ take the place of $r_{\max}$ and $r_{\min}$, where $\ell_+$ and $\ell_-$ are two numbers such that $e^{-\ell_-}\Gamma_A\le\omega_A\le e^{\ell_+}\Gamma_A$. They bound how far the prepared state rises above equilibrium and falls below it. Such numbers exist whenever $\omega_A$ has full rank, and taking the trace of the inequalities shows that they are nonnegative. We leave them free for now, and choose the smallest ones after the proof.

\begin{proposition}\label{prop:converse}
Suppose a battery implements $\Ecal$ and $e^{-\ell_-}\Gamma_A\le\omega_A\le e^{\ell_+}\Gamma_A$ with $\ell_\pm$ finite. Then
\begin{equation}
  \tchoi(\Ecal)\le e^{\ell_++\ell_-}\,\tchoi(\Ecal)^R .
\end{equation}
\end{proposition}

\begin{proof}
Let $Y_{SA}=\Ch_{\Gamma\otimes\Gamma_A}(\Mcal)$ denote the joint Choi state of the system--battery channel $\Mcal$, with tensor factors ordered as $S_{\rm out}A_{\rm out}S_{\rm ref}A_{\rm ref}$. This state is built from the purified Gibbs state, so it already contains the Gibbs weights of the battery. To describe a battery prepared in $\omega_A$ instead, we must therefore divide $\omega_A$ by these weights, and we write $\hat{\omega}\coloneqq\Gamma_A^{-1/2}\omega_A\Gamma_A^{-1/2}$. For a classical battery its diagonal entries are the ratios $r_a$ above. Expanding Eq.~\eqref{eq:dilation} in an eigenbasis of $\Gamma_A$ gives
\begin{gather}
  \tchoi(\Ecal)=\Xi(\hat\omega^{\,T}),\nonumber\\
  \Xi(O)\coloneqq\tr_{A_{\rm out}A_{\rm ref}}\big[Y_{SA}\,(\id\otimes O)\big],\label{eq:contract}
\end{gather}
where $O$ acts on $A_{\rm ref}$ and the transpose is taken in that battery eigenbasis. With the battery at equilibrium, $\hat\omega=\id$ and the reduced channel has Choi state $G=\Xi(\id)$. Multiplying the hypothesis on $\omega_A$ by $\Gamma_A^{-1/2}$ on both sides gives $e^{-\ell_-}\id\le\hat\omega\le e^{\ell_+}\id$, and the transpose $\hat\omega^{\,T}$ satisfies the same bounds. The linear map $\Xi$ is positive because $Y_{SA}\ge0$, so it preserves the order of operators. Applying it to the three terms, we pass from bounds on the battery to bounds on the channel:
\begin{equation}\label{eq:walls}
  e^{-\ell_-}G\;\le\;\tchoi(\Ecal)\;\le\;e^{\ell_+}G .
\end{equation}
Detailed balance of $\Mcal$ makes $G$ invariant under reversal. The global reversal is conjugation by $(\mathcal V\F)_{SA}=(\mathcal V\F)_S\otimes(\mathcal V\F)_A$, because the time reversal factorises, and the battery factor is a unitary on the traced systems, which drops out of the partial trace. Hence $Y_{SA}=Y_{SA}^R$ implies $G=G^R$. Applying the order-preserving map $R$ to the left inequality in Eq.~\eqref{eq:walls} gives $e^{-\ell_-}G\le\tchoi(\Ecal)^R$. Combining this with the right inequality gives $\tchoi(\Ecal)\le e^{\ell_+}G\le e^{\ell_++\ell_-}\tchoi(\Ecal)^R$.
\end{proof}

The tightest choices are $\ell_+=\Dmax(\omega_A\|\Gamma_A)$ and $\ell_-=\Dmax(\Gamma_A\|\omega_A)$, the logarithms of the largest eigenvalue of $\hat\omega$ and of the inverse of its smallest. The forward comparison contributes $\ell_+$ to the bound and the reverse comparison contributes $\ell_-$. Their sum is Hilbert's projective distance from equilibrium~\cite{birkhoff57,reeb11},
\begin{align}\label{eq:lambda}
  \Lambda(\omega_A\|\Gamma_A)&\coloneqq\Dmax(\omega_A\|\Gamma_A)+\Dmax(\Gamma_A\|\omega_A)
  \nonumber\\
  &=\log\frac{\lambda_{\max}(\hat\omega)}{\lambda_{\min}(\hat\omega)}.
\end{align}
Thus every implementing battery satisfies $\delta_{\max}(\Ecal)\le\Lambda(\omega_A\|\Gamma_A)$. The distance is zero at equilibrium and infinite for a singular battery state. More generally, $\Lambda(\rho\|\sigma)$ is defined by the same sum, with value $+\infty$ when the supports differ. For a classical battery it gives $\log(r_{\max}/r_{\min})$, and for the degenerate qubit of Eq.~\eqref{eq:bit} it gives precisely the bias $\log k$.

For a battery at equilibrium, $\omega_A=\Gamma_A$, the bound gives $\delta_{\max}(\Ecal)=0$. A battery at equilibrium therefore cannot break detailed balance, and a channel that is not detailed balanced always has a positive cost.

\begin{figure*}[t]
\centering
\definecolor{stepforward}{RGB}{200,95,20}%
\definecolor{stepbackward}{RGB}{120,70,150}%
\setlength{\unitlength}{0.47\textwidth}\divide\unitlength by 1130
\begin{picture}(1130,705)
  \put(0,0){\includegraphics[trim=21.6 115.6 6.7 50.4,clip,width=0.47\textwidth]{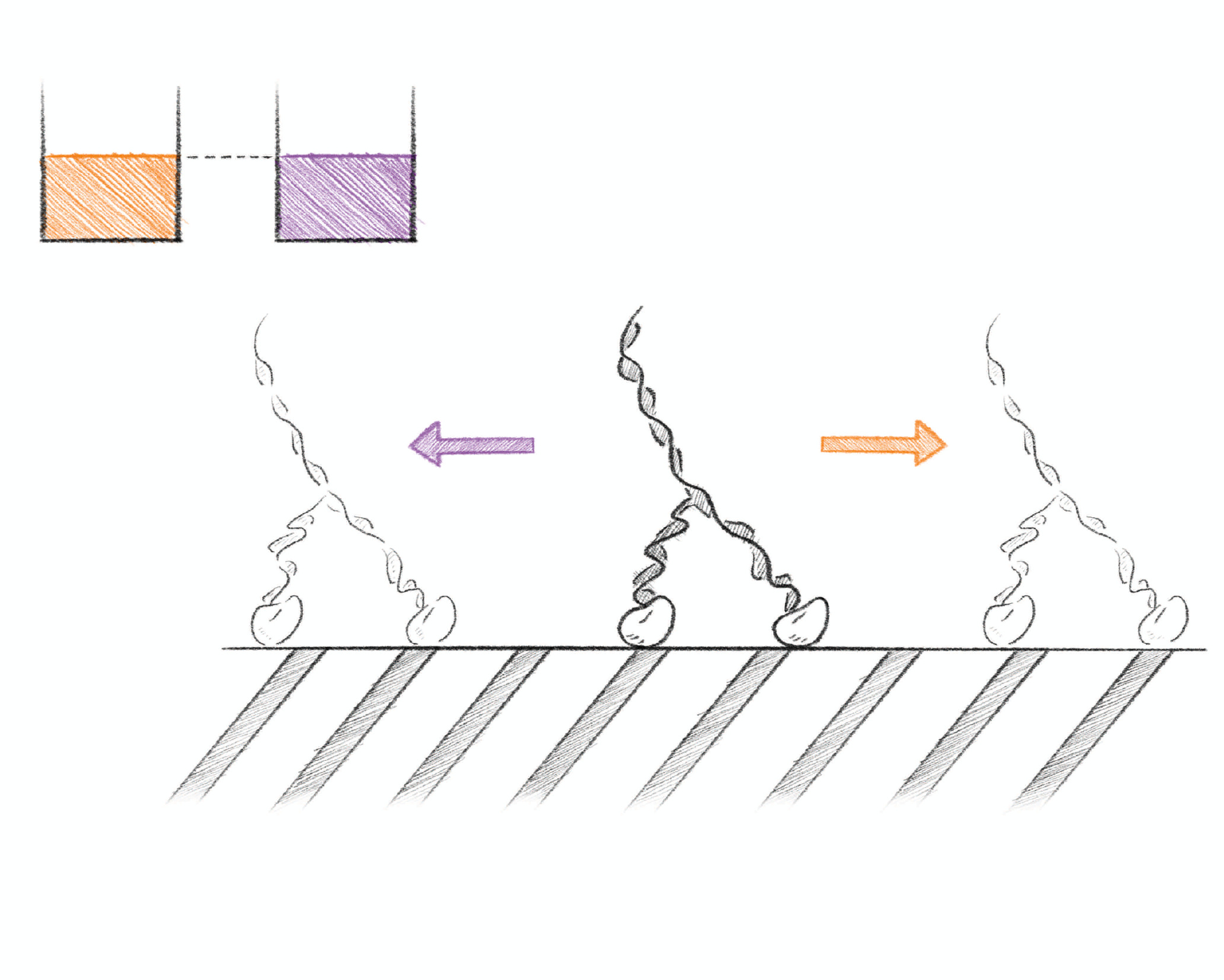}}
  \put(5,20){\small(a)}
  \put(75,480){\makebox(0,0)[b]{\small\strut ATP}}
  \put(300,480){\makebox(0,0)[b]{\small\strut ADP\,+\,P}}
  \put(425,390){\makebox(0,0)[b]{\strut\color{stepbackward}$q$}}
  \put(817,390){\makebox(0,0)[b]{\strut\color{stepforward}$p$}}
\end{picture}\hfill
\begin{picture}(1130,705)
  \put(0,0){\includegraphics[trim=21.6 115.6 6.7 50.4,clip,width=0.47\textwidth]{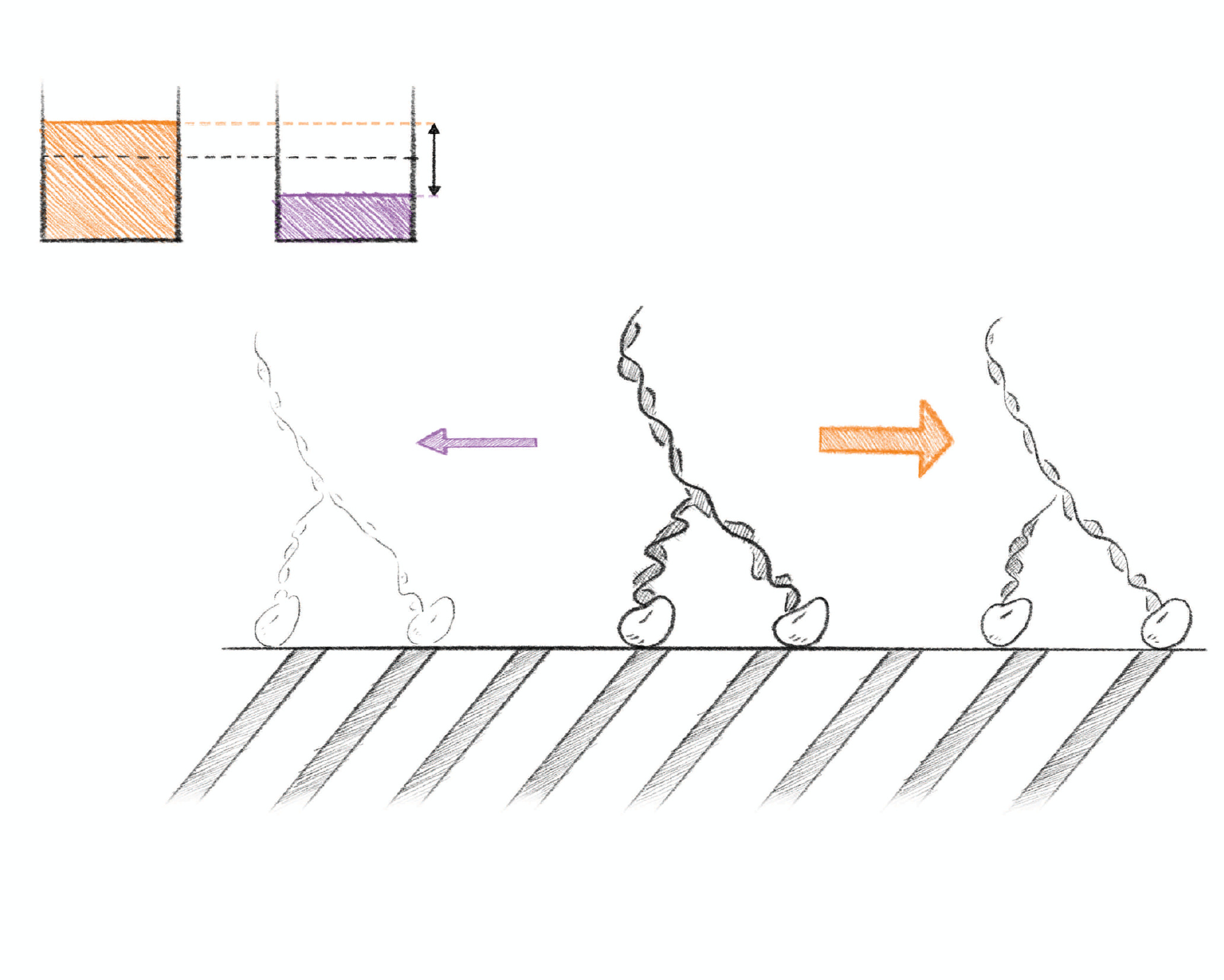}}
  \put(5,20){\small(b)}
  \put(75,480){\makebox(0,0)[b]{\small\strut ATP}}
  \put(300,480){\makebox(0,0)[b]{\small\strut ADP\,+\,P}}
  \put(400,623){\makebox(0,0)[l]{$\beta\Delta\mu$}}
  \put(425,390){\makebox(0,0)[b]{\strut\color{stepbackward}$q$}}
  \put(817,390){\makebox(0,0)[b]{\strut\color{stepforward}$p$}}
\end{picture}
\caption{\textbf{A molecular motor driven by a flip battery, without and with a bias.} Kinesin on a microtubule, drawn as an ideal motor with a single mechanochemical cycle at zero load, steps forward with probability $p$ and backward with probability $q$ (arrow widths). In this model a forward step consumes one ATP and the reverse step synthesises one ATP from ADP and phosphate (P). The level in each tank is the chemical potential of that state of the battery in units of $k_BT$, and equal levels mean equilibrium between the two states. (a) Equal levels give $p=q$, a detailed-balanced step that costs nothing, and favours neither direction. (b) ATP lies $\beta\Delta\mu$ above ADP+P, and the minimum bias per step is $\log(p/q)$. For the single cycle at zero load, the chemical affinity satisfies $\beta\Delta\mu\ge\log(p/q)$ [Eq.~\eqref{eq:singlecycle}].}
\label{fig:motor}
\end{figure*}

\subsection{Proof: Achievability}\label{sec:achiev}

To attain the lower bound of Theorem~\ref{thm:main}(i), we use a joint channel $\Mcal$ that obeys detailed balance, and so favours neither direction, to implement a GP channel $\Ecal$ that favours one. We therefore include both directions in $\Mcal$ and use the level of a degenerate qubit battery to select one of them. Suppose that the system undergoes $\Ecal$ when the battery is in level $0$, and the physical reverse $\Ecal^\Theta$ when it is in level $1$. At equilibrium the two levels are equally populated and neither direction is favoured. If we prepare the battery in level $0$ we obtain $\Ecal$, but this requires an infinite bias. In any other situation the battery sometimes selects $\Ecal^\Theta$, and we obtain a mixture of the two channels instead.

When the bias is finite, we therefore let the battery select between a different channel $\Kcal$ and its physical reverse $\Kcal^\Theta$, where $\Kcal$ is defined by the requirement that their mixture is the target $\Ecal$. For level populations $r_0/2>r_1/2$ this reads
\begin{equation}\label{eq:mixture}
  \tfrac{r_0}{2}\,\tchoi(\Kcal)+\tfrac{r_1}{2}\,\tchoi(\Kcal)^R=\tchoi(\Ecal).
\end{equation}
Mixing a channel with its physical reverse makes it less asymmetric in time, so $\Kcal$ must be more asymmetric than $\Ecal$. A channel $\Kcal$ that satisfies this equation exists if and only if the bias $\log(r_0/r_1)$ is at least $\delta_{\max}(\Ecal)$, so the battery attains the bound.

It remains to choose what happens to the battery, so that $\Mcal$ obeys detailed balance. In a film played backwards $\Kcal$ appears as $\Kcal^\Theta$, and the battery transition that accompanies it is reversed as well. If time reversal fixes the battery levels, we let the battery jump $0\to1$ while the system undergoes $\Kcal$, and $1\to0$ while it undergoes $\Kcal^\Theta$. In the film each of these two processes appears as the other, and $\Mcal$ is unchanged. The construction below also covers a battery whose levels change under time reversal.

\begin{proposition}\label{prop:achiev}
Let $\Ecal\in\GP$ and $\delta_{\max}(\Ecal)\le L\le\infty$ with $L>0$, and take a degenerate qubit battery $\omega_A$ with bias $L$ and any admissible time reversal $\Theta_A$, written in its eigenbasis as $\omega_A=\mathrm{diag}(r_0,r_1)/2$, with $r_0+r_1=2$ and $r_0/r_1=e^L$, so that $r_1=0$ at $L=\infty$. Define $X$ by
\begin{equation}\label{eq:X}
  X\coloneqq\frac{r_0\,\tchoi(\Ecal)-r_1\,\tchoi(\Ecal)^R}{r_0^2-r_1^2},
\end{equation}
channels $\Kcal_0,\Kcal_1$ by $\tchoi(\Kcal_0)=2X$ and $\tchoi(\Kcal_1)=2X^R$, so that $\Kcal_1=\Kcal_0^\Theta$, and
\begin{equation}\label{eq:flip}
  \begin{aligned}
    \Mcal(\rho)\coloneqq{}&\Kcal_0\big(\bra0\rho\ket0\big)\otimes\Theta_A\ket1\!\bra1\Theta_A^{-1}\\
    &+\Kcal_1\big(\bra1\rho\ket1\big)\otimes\Theta_A\ket0\!\bra0\Theta_A^{-1}.
  \end{aligned}
\end{equation}
Then $\Lambda(\omega_A\|\Gamma_A)=L$, and $\Mcal$ is a detailed-balanced dilation of $\Ecal$.
\end{proposition}

\begin{proof}
At the stated bias, Eq.~\eqref{eq:X} gives $X\ge0$, so both branches are completely positive. Since $\Ecal$ preserves the Gibbs state, $\tr_{\rm out}(2X)=\tr_{\rm out}(2X^R)=\Gamma$, so they are also trace preserving. A transition from $\ket a$ to $\Theta_A\ket{1-a}$ reverses to the battery transition in the other branch, where the system undergoes the reversed channel. Reversal thus exchanges the branches and leaves $\Mcal$ invariant. Weighting them by the prepared battery populations gives $r_0X+r_1X^R=\tchoi(\Ecal)$ and recovers the target at bias $L$. Appendix~\ref{app:achiev} verifies these identities, including the pure-battery limit.
\end{proof}

We now have both ingredients of Theorem~\ref{thm:main}: a lower bound (Proposition~\ref{prop:converse}) and a degenerate qubit battery that attains it (Proposition~\ref{prop:achiev}). The theorem follows by combining them.
\begin{proof}[Proof of Theorem~\ref{thm:main}]
Part (i) is Proposition~\ref{prop:converse}. In part (ii) the condition is necessary by part (i), since $\Lambda=\log k$ for a degenerate qubit battery. It is sufficient by Proposition~\ref{prop:achiev} with $L=\log k$ when $k>1$. When $k=1$ the battery is at equilibrium and the condition reads $\delta_{\max}(\Ecal)=0$, so $\Ecal$ is detailed balanced and the dilation $\Mcal=\Ecal\otimes\mathrm{id}_A$ implements it. So the degenerate qubit batteries that implement $\Ecal$ are those with bias at least $\delta_{\max}(\Ecal)$, and $C(\Ecal)=\delta_{\max}(\Ecal)$ is attained.
\end{proof}

\section{Implementation in physical systems}\label{sec:example}

\begin{figure}[t]
\centering
\includegraphics[width=\columnwidth]{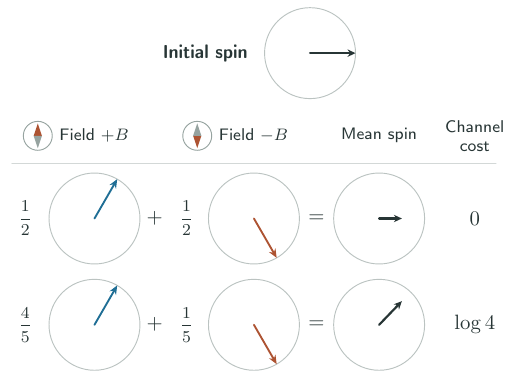}
\caption{\textbf{A spin in the field of a magnet of uncertain orientation.}
Each disk shows the Bloch equator viewed along the field axis. The magnet keeps its orientation as the spin passes, turning the initial spin by $\varphi=\pi/3$ in one sense or the other. The black arrow in each row gives the mean spin. In the physical reverse of the channel the two weights are exchanged, so with equal weights the channel obeys detailed balance. With four-to-one odds its minimum implementation cost is $\log 4$, attained by the magnet itself.}
\label{fig:spin}
\end{figure}

The two systems below implement their channels with degenerate qubit batteries of two kinds, which differ in how time reversal acts on the battery levels. If $\Theta_A$ fixes each level, the battery in Eq.~\eqref{eq:flip} goes from $0$ to $1$ while the system undergoes $\Kcal_0$, and from $1$ to $0$ while it undergoes $\Kcal_1$, and we call it a \emph{flip battery}. If $\Theta_A$ exchanges the two levels, the battery stays in the level that selected the system channel, and we call it a \emph{stay battery}. For the dilations of both batteries we refer to App.~\ref{app:achiev}. In an ideal molecular motor each step changes the state of a flip battery (Fig.~\ref{fig:motor}). A magnet acting on a spin is a stay battery, because its two orientations select opposite rotations and it keeps its orientation (Fig.~\ref{fig:spin}).

Since the two levels of the battery have the same energy, $k_BT$ times its bias, $k_BT\log(r_0/r_1)$, is a difference of chemical potentials, an affinity that favours one direction of a transition without exchanging energy. Degenerate two-level systems used in this way are the information reservoirs of stochastic thermodynamics~\cite{mandal12, deffner13, barato14, strasberg17, trigal26}.

\subsection{A flip battery: a molecular motor}\label{sec:motor}

We illustrate the flip battery with a minimal model of a molecular motor. The motor moves among $N\ge3$ states of equal energy on a ring, which represent its positions on a periodic track. The position operator is even under time reversal, so $\Theta$ maps each position state to itself. In one use, we assume that the motor undergoes a channel that first dephases the input in the position basis and then steps forward with probability $p$, backward with probability $q$, and stays put with probability $1-p-q$, where $p>q>0$. This motor channel is the target whose cost we compute, and the battery must reproduce its step probabilities.

Since the positions have equal energies, the Gibbs distribution is uniform. The motor channel acts in the same way at every position, so it preserves this distribution and its Faist--Renner cost vanishes. It breaks detailed balance nonetheless, because at equilibrium the step from each position to the next occurs with probability $p/N$ and the reverse step with probability $q/N$. The log-ratio of these two probabilities is the time asymmetry of Eq.~\eqref{eq:deltaclass}, so by Theorem~\ref{thm:main} the cost is $\log(p/q)$, attained by a degenerate qubit battery with populations in the ratio $p:q$.

Real molecular motors are proteins that move along a track in discrete steps, usually powered by a chemical fuel, adenosine triphosphate (ATP). Thermal fluctuations make them step backwards as well as forwards, and the fuel supplies their preference for one direction. Since the cost depends only on the step odds $p/q$, counting forward and backward steps suffices to estimate the bias required to reproduce them.

One such motor, kinesin-1, carries cargo inside cells by walking along a protein filament called a microtubule, in steps of $8$~nm. We model its binding sites by the sites of this ring and count one observed step as one channel use, with probabilities $p$ and $q=1-p$ for the two directions. At zero load the sites are equivalent, so this position-step channel preserves the Gibbs state. Optical-trap measurements give the fit $p/q=802\exp[-(0.95\,\mathrm{pN}^{-1})F]$ for loads $F$ between about $2$ and $10$~pN~\cite{carter05}. Extrapolating to zero load, we estimate that reproducing the observed step probabilities requires a battery whose two states differ in chemical potential by at least $k_BT\log 802\approx6.7\,k_BT$.

Relating these odds to chemical work requires a model. Consider an ideal motor with a single mechanochemical cycle (Fig.~\ref{fig:motor}). Each complete forward cycle hydrolyses one ATP into adenosine diphosphate (ADP) and phosphate (P), releasing free energy $\Delta\mu$ and doing work $Fd$ against the load over a distance $d$. The reverse cycle synthesises one ATP. We count each crossing of the mechanical link as a step, so at stationarity $p/q$ is the ratio of the forward and backward fluxes on that link. In the product of flux ratios around the cycle the stationary populations cancel. Local detailed balance on each link then gives $\beta(\Delta\mu-Fd)$ for the sum of the log flux ratios~\cite{seifert12}. If the stationary current is positive, the forward flux exceeds the backward flux on every link of the single cycle. Each log flux ratio is then positive, so
\begin{equation}\label{eq:singlecycle}
  0<\log\frac pq\le\beta(\Delta\mu-Fd).
\end{equation}
The gap is the sum of the log flux ratios on the chemical links and tends to zero as those links approach local equilibrium. At zero load the chemical affinity $\beta\Delta\mu$ can therefore exceed the minimum bias $\log(p/q)$ needed to reproduce the step odds.

\subsection{A stay battery: a spin and a magnet}\label{sec:spin}

A magnet of uncertain orientation is an optimal battery for spin precession whenever reversing its orientation changes the spin channel. Without an external field a spin-$\tfrac12$ has the Hamiltonian $H=0$, so its Gibbs state is $\id/2$ at every temperature, and its time reversal is $\Theta=i\sigma_yK$, which reverses every spin component. A magnetic field $B\hat{\mathbf n}$, with $\hat{\mathbf n}$ a unit vector, adds the Hamiltonian $H_B=\tfrac12\hbar\omega_B\,\hat{\mathbf n}\cdot\boldsymbol\sigma$, where $\boldsymbol\sigma=(\sigma_x,\sigma_y,\sigma_z)$ and the Larmor frequency $\omega_B$ is proportional to $B$. In a time $t$ the spin precesses about $\hat{\mathbf n}$ by the angle $\varphi=\omega_Bt$, through the unitary $U_B=e^{-itH_B/\hbar}=e^{-i\varphi\,\hat{\mathbf n}\cdot\boldsymbol\sigma/2}$, and reversing the field gives $U_{-B}=U_B^\dagger$.
Every unitary preserves $\id/2$, so for the Faist--Renner cost every rotation of the spin is free.
For the cost of Theorem~\ref{thm:main}, by contrast, a generic rotation is not free, because the field that drives it is odd under time reversal and makes the rotation break detailed balance.
We include the source of the field in the model as a single-domain magnet whose orientation, up or down, is a degenerate two-level system $A$ with $\Theta_A=\sigma_xK$, since reversing time reverses the orientation. When the magnet points up the spin precesses in $B$, and when it points down it precesses in $-B$. The joint unitary on the magnet and spin is
\begin{equation}\label{eq:spinmagnet}
  W=\ketbra{\uparrow}{\uparrow}\otimes U_B+\ketbra{\downarrow}{\downarrow}\otimes U_B^\dagger .
\end{equation}

\begin{proposition}\label{prop:spinmagnet}
Let $\varphi\notin\pi\mathbb Z$.
\begin{enumerate}
  \item[(i)] The physical reverse of precession in $B$ is precession in $-B$. Precession in a field of known sign is not detailed balanced, and its cost is infinite.
  \item[(ii)] The joint channel $\Mcal(X)=WXW^\dagger$ on $A\otimes S$ obeys detailed balance.
  \item[(iii)] If the orientation of the magnet is distributed as $\omega_A=\mathrm{diag}(q_0,q_1)$ with $q_0>q_1>0$, the spin undergoes $\Ecal(\cdot)=q_0\,U_B(\cdot)U_B^\dagger+q_1\,U_B^\dagger(\cdot)U_B$, and
  \begin{equation}
    C(\Ecal)=\Lambda(\omega_A\|\Gamma_A)=\log\frac{q_0}{q_1},
  \end{equation}
  so the magnet is an optimal battery.
\end{enumerate}
For $\varphi\in\pi\mathbb Z$ precession is its own physical reverse and costs nothing.
\end{proposition}

\begin{proof}
At $\Gamma\propto\id$ the KMS dual of $U\cdot U^\dagger$ is $U^\dagger\cdot U$. Since $\Theta$ is antiunitary and reverses each $\sigma_k$, $\Theta U_B^\dagger\Theta^{-1}=U_B^\dagger$, so the physical reverse of precession in $B$ is conjugation by $U_B^\dagger=U_{-B}$. Precession in $B$ is its own physical reverse only if $U_B^\dagger$ is proportional to $U_B$, which happens only for $\varphi\in\pi\mathbb Z$; otherwise Proposition~\ref{prop:kraus} gives an infinite cost. For (ii), $\Theta_A\otimes\Theta$ exchanges the two projectors of the magnet and fixes both $U_B$ and $U_B^\dagger$, so it maps $W^\dagger$ to $W$, which is detailed balance of a unitary channel at $\Gamma_A\otimes\Gamma\propto\id$. For (iii), tracing out the magnet gives $\Ecal$, the mixture of Proposition~\ref{prop:coin} with $\Phi=U_B\cdot U_B^\dagger$ and $\epsilon=q_1$. For $\Gamma=\id/2$ the normalised vectorisation of $U$ is $(U\otimes\id)\ket{\Psi_\Gamma}$, and the Choi states of $\Phi$ and $\Phi^\Theta$ project onto the vectorisations of $U_B$ and $U_B^\dagger$. These vectors are not parallel, so $\delta_{\max}(\Ecal)=\log(q_0/q_1)$, and $\Lambda(\omega_A\|\id/2)=\log(2q_0)-\log(2q_1)$ is the same number.
\end{proof}

For $\varphi\notin\pi\mathbb Z$, Proposition~\ref{prop:spinmagnet} shows that the magnet's unequal populations supply the preferred sense of precession. The joint dynamics obeys detailed balance, and the cost of the mixture is the log-odds of the magnet's orientation. At $\varphi\in\pi\mathbb Z$ both orientations give the same spin channel, so its cost is zero even for a biased magnet.

For two GP channels $\Ecal_{+}$ and $\Ecal_{-}$ at opposite fields with the same Gibbs state, we can include a classical field register in the target. The joint channel reads the sign of the field, applies the corresponding channel to the system and leaves the sign unchanged. Since time reversal exchanges the two signs, the joint channel obeys detailed balance if and only if $\Ecal_{+}=\Ecal_{-}^{\Theta}$, the Onsager--Casimir relation~\cite{onsager31a,onsager31,casimir45}. This relation need not imply detailed balance at fixed field. Proposition~\ref{prop:onsager} in App.~\ref{app:extensions} gives the least bias of an additional qubit battery for this joint target.

\section{Many copies and errors}\label{sec:copies}

Theorem~\ref{thm:main} gives the cost of a single use of the target channel, whereas a device is usually run many times. Suppose we want it to apply the same GP channel $\Phi$ independently to $n$ systems. The target is the product channel $\Phi^{\otimes n}$. If the device must implement this channel exactly, additivity gives $C(\Phi^{\otimes n})=n\,C(\Phi)$ (Proposition~\ref{prop:additive} in App.~\ref{app:extensions}). Dividing by $n$ gives the exact cost per use, $C(\Phi)=\delta_{\max}(\Phi)$, for any number of copies.

If we allow an error $\epsilon$ on the whole collection, we may implement any channel within diamond distance $\epsilon$ of $\Phi^{\otimes n}$. For two channels $\Ecal'$ and $\Ecal$, the diamond norm of their difference is
\begin{equation}\label{eq:diamonddistance}
  \lVert\Ecal'-\Ecal\rVert_{\diamond}
  =\max_{\rho}\bigl\lVert
    (\Ecal'\otimes\mathrm{id}_{\rm ref})(\rho)-(\Ecal\otimes\mathrm{id}_{\rm ref})(\rho)
  \bigr\rVert_{1},
\end{equation}
where the maximum runs over all joint density operators of the input system $S$ and a reference system of the same dimension, and $\lVert X\rVert_{1}=\tr\sqrt{X^{\dagger}X}$. Half of this norm, the diamond distance, lies between zero and one and is the largest change in the probability of a single outcome of a joint measurement on the output and reference~\cite{watrous18}.

We obtain $C_\epsilon(\Ecal)$ by minimising the exact cost $C(\Ecal')$ over all channels $\Ecal'$ within distance $\epsilon$ of the target $\Ecal$,
\begin{equation}\label{eq:smoothcost}
  C_\epsilon(\Ecal)\coloneqq\inf\big\{C(\Ecal')\,:\,\Ecal'\ \text{a channel},\ \tfrac12\|\Ecal'-\Ecal\|_\diamond\le\epsilon\big\}.
\end{equation}
Here the target is $\Phi^{\otimes n}$, with Gibbs state $\Gamma^{\otimes n}$ and time reversal $\Theta^{\otimes n}$, and the channel $\Ecal'$, with its battery and dilation, may act jointly on all $n$ systems.

An error of one half already makes the implementation free. A device that applies $\Phi^{\otimes n}$ or its physical reverse $(\Phi^\Theta)^{\otimes n}$ with equal probability runs the reversed process half of the time, yet it obeys detailed balance, because the two branches are each other's physical reverse, and it therefore needs no battery. Its distance from the target is half the distance between the branches, at most $1/2$, so $C_\epsilon(\Phi^{\otimes n})=0$ for every $\epsilon\ge\tfrac12$. For a smaller error the battery only has to bias this choice of direction. With probability $1-\epsilon$ the device applies $\Phi$ to every system, and with probability $\epsilon$ it applies $\Phi^\Theta$ to every system, giving the channel
\begin{equation}\label{eq:blockmixture}
  (1-\epsilon)\Phi^{\otimes n}+\epsilon(\Phi^\Theta)^{\otimes n}
\end{equation}
within distance $\epsilon$ of the target. Battery populations in the ratio $(1-\epsilon)/\epsilon$ are sufficient to implement this mixture (Proposition~\ref{prop:coin}). Since one qubit battery selects the direction for all $n$ copies, the total bias is bounded independently of $n$ and the cost per use at fixed tolerance satisfies
\begin{equation}\label{eq:regularisedcost}
  \lim_{n\to\infty}\frac{C_\epsilon(\Phi^{\otimes n})}{n}=0
  \qquad (0<\epsilon<\tfrac12).
\end{equation}
The order of the two limits matters. If we hold $n$ fixed and let $\epsilon\to0^+$ first, the approximating channels converge to the target, and the cost approaches the exact cost $C(\Phi^{\otimes n})=n\,C(\Phi)$ (App.~\ref{app:exponent}). The subsequent limit in $n$ therefore gives the exact cost per use $C(\Phi)$.\footnote{In the Faist--Renner setting of Sec.~\ref{sec:setup}, all GP operations are free, so implementing $\Phi$ exactly requires no work from an information battery. Its thermodynamic capacity, which gives the asymptotic work cost~\cite{faist19,faist21} and extractable work per use~\cite{navascues15,faist19}, also vanishes.}

We can also let the tolerance decrease as the number of uses grows. Suppose we require $\epsilon_n=e^{-nr}$ with $r>0$. For large $n$, choosing the reversed branch of Eq.~\eqref{eq:blockmixture} with probability $\epsilon_n$ uses battery log-odds $\log[(1-\epsilon_n)/\epsilon_n]$, which grow as $nr$. We can also implement the target exactly at cost $n\,\delta_{\max}(\Phi)$. Taking the cheaper of these two options gives an asymptotic upper bound of $\min\{r,\delta_{\max}(\Phi)\}$ per use.

\begin{figure}[t]
\centering
\includegraphics[width=\columnwidth]{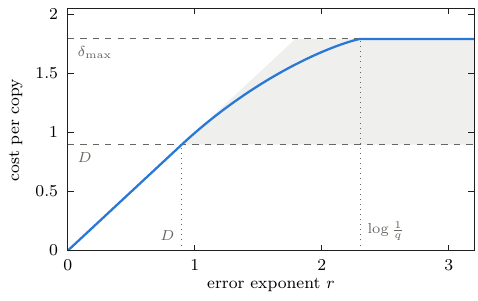}
\caption{\textbf{Limiting cost per copy at error $e^{-nr}$.} The curve shows the bias per copy that the motor of Sec.~\ref{sec:motor} needs when the error allowed on $n$ copies falls as $e^{-nr}$. By Proposition~\ref{prop:exponent}, the cost of a GP channel lies between $\min\{r,D\}$ and $\min\{r,\delta_{\max}\}$, shaded here for the motor's mean entropy production per copy $D$ and exact cost $\delta_{\max}$ (dashed lines). The two bounds coincide up to $r=D$, where the exponent is paid in full. Beyond it the motor pays less than $r$ and reaches its exact cost at $r=\log\frac1q$ (dotted lines). We plot Eq.~\eqref{eq:motorrate} (App.~\ref{app:exponent}) for $p=0.6$ and $q=0.1$, so that $D=(p-q)\log\frac pq\approx0.90$ and $\delta_{\max}=\log\frac pq\approx1.79$, and between the dotted lines we solve $c+I(c)=r$ numerically, where $I$ is the rate function of the entropy production per copy.}
\label{fig:rate}
\end{figure}

How far can the cost fall below this bound? Suppose $\Phi$ breaks detailed balance and let $D=D\big(\tchoi(\Phi)\|\tchoi(\Phi)^{R}\big)$ be the quantum relative entropy of the forward and reversed Choi states. For any $0<a<D$ and all sufficiently large $n$, quantum Stein's lemma~\cite{hiai91} gives a test that accepts $n$ copies of the forward state with probability at least $1/2$ and $n$ copies of the reversed state with probability at most $e^{-na}$. For any approximation within diamond distance $\epsilon_{n}$, the first probability is at least $1/2-\epsilon_{n}$ and the second is at most $e^{-na}+\epsilon_{n}$. Applying the battery bound to their ratio for every such $a$ gives $\liminf_{n\to\infty} C_{\epsilon_{n}}(\Phi^{\otimes n})/n\ge\min\{r,D\}$ (Proposition~\ref{prop:exponent} in App.~\ref{app:exponent}). For $0<r\le D$ the two bounds coincide, so the cost per use tends to $r$.

For a classical channel, $D$ is the mean entropy production per use, since the two Choi states record the distributions of forward and reversed jumps at stationarity~\cite{seifert12,parrondo09}.
For the motor we derive the limiting cost per use analytically even for $r>D$ (Fig.~\ref{fig:rate}). Whenever the odds of a step sequence against its reverse exceed the battery odds, we transfer probability to the reverse sequence until the two ratios agree. The resulting cost per use rises more slowly than $r$ until $r=\log(1/q)$, where it reaches the exact cost $\log(p/q)$ of a step (Proposition~\ref{prop:motorrate} in App.~\ref{app:exponent}).

\section{Measuring the cost}\label{sec:consequences}

So far we have computed the cost from a description of the channel. In an experiment we may have only the device, which runs forward in time, while the cost compares the channel with its physical reverse. Can we measure the cost without building the reverse? The physical reverse describes the same experiment at equilibrium seen in a film played backwards, in which an event appears as often as the reversed event occurs in the original experiment. We can therefore obtain both probabilities from the same device, one by looking for the event and the other by looking for its reverse. The event must involve the input as well as the output, and for a quantum channel a reference system keeps the record of the input.

We prepare the system and a reference in the purified Gibbs state $\ket{\Psi_\Gamma}$ and apply $\Ecal$ to the system. We then measure the output and reference jointly and record only whether a chosen outcome occurs. If $T$ represents this outcome, $\id-T$ represents all other outcomes taken together. Both operators are positive, so $0\le T\le\id$. By the Born rule, the probability of the chosen outcome is $\tr[T\,\tchoi(\Ecal)]$.

To find how often the same outcome would occur for the physical reverse, we repeat the experiment with the same device, this time applying the unitary $\mathcal V\F$ to the output and reference just before the measurement. By Eq.~\eqref{eq:rtheta} the state we measure is now $\tchoi(\Ecal)^R$. Since $\mathcal V\F$ is its own inverse, we obtain the same probability by leaving the state unchanged and replacing $T$ in the measurement by $R(T)\coloneqq\mathcal V\F\,T\,\F\mathcal V^\dagger$,

\begin{equation}\label{eq:reversedoutcome}
  \tr\big[R(T)\,\tchoi(\Ecal)\big]=\tr\big[T\,\tchoi(\Ecal)^R\big].
\end{equation}

For a classical channel, if $T$ represents the event that the system starts in level $n$ and ends in level $m$, then $R(T)$ represents the event that it starts in level $m$ and ends in level $n$. We can count both events in the same record of initial and final levels. For the motor the largest ratio of their probabilities is $p/q$.

For a GP channel, the largest such ratio over all joint measurements and outcomes gives the minimum population ratio of a degenerate qubit battery. Even if we measure just one pair of probabilities, the logarithm of their ratio gives a lower bound on the required bias.

\begin{proposition}\label{prop:accuracy}
Let $\Ecal$ be a quantum channel and $Y=\tchoi(\Ecal)$.
\begin{enumerate}
  \item[(i)] The largest value of $\log\big(\tr[TY]/\tr[TY^R]\big)$ over all $T\ge0$ on the output and reference with $\tr[TY]>0$ is $\Dmax(Y\|Y^R)=\delta_{\max}(\Ecal)$. The ratio is infinite when its denominator vanishes.
  \item[(ii)] If a battery with finite $\Lambda=\Lambda(\omega_A\|\Gamma_A)$ implements $\Ecal$, then for every $T\ge0$
  \begin{equation}\label{eq:testratio}
    e^{-\Lambda}\tr[TY^R]\le\tr[TY]\le e^{\Lambda}\tr[TY^R].
  \end{equation}
\end{enumerate}
\end{proposition}

\begin{proof}
The inequality $Y\le kY^R$ holds if and only if $\tr[TY]\le k\tr[TY^R]$ for every $T\ge0$. The least such $k$ is therefore the supremum of the ratios of the two traces, and its logarithm is $\Dmax(Y\|Y^R)=\delta_{\max}(\Ecal)$. For (ii), Proposition~\ref{prop:converse} gives $Y\le e^{\Lambda}Y^R$. Applying the order-preserving involution $R$ gives $Y^R\le e^{\Lambda}Y$, and we take the trace of both inequalities against $T$.
\end{proof}

Dividing any nonzero $T\ge0$ by its largest eigenvalue leaves the ratio in Proposition~\ref{prop:accuracy}(i) unchanged. We can therefore restrict the maximisation to $0\le T\le\id$. The channel obeys detailed balance if and only if every outcome has the same probability in the two experiments.

When we choose the input state on each run, we can keep a classical record of our choice and measure only the output. This avoids both the preparation of an entangled state and a joint measurement with a reference. To see whether we can still attain the maximum in Eq.~\eqref{eq:deltainf}, suppose we prepare the system in a state $\rho$, apply $\Ecal$ and look for the outcome represented by $0\le O\le\id$. The test succeeds with probability $s=\tr[O\,\Ecal(\rho)]$.

The \emph{reversed test} exchanges the roles of $\rho$ and $O$. It starts from the outcome we looked for and asks for the state we prepared. At equilibrium the two starting points need not be equally likely, so before comparing the two tests we must weight the reversed one with the Gibbs state. For a classical channel, the test that prepares $n$ and looks for $m$ has $s=P(m|n)$, and its reversed test has the weighted score $\tilde s=\gamma_mP(n|m)/\gamma_n$. The ratio $s/\tilde s$ is then the ratio of Eq.~\eqref{eq:deltaclass}.

For a quantum channel we also reverse the time-odd quantities, and the reversed test has the input and the scoring operator
\begin{equation}\label{eq:reversedtest}
  \begin{aligned}
    \tilde\rho&\coloneqq\Gamma^{1/2}\,\Theta O\Theta^{-1}\,\Gamma^{1/2},\\
    \tilde O&\coloneqq\Gamma^{-1/2}\,\Theta\rho\Theta^{-1}\,\Gamma^{-1/2}.
  \end{aligned}
\end{equation}
The Gibbs weights in Eq.~\eqref{eq:reversedtest} mean that $\tilde\rho$ need not have unit trace and $\tilde O$ may have eigenvalues greater than one. For $O\ne0$, we prepare $\tilde\rho/\tr\tilde\rho$, apply $\Ecal$ and measure the observable $\tilde O$ on the output. Multiplying the mean outcome by $\tr\tilde\rho$ gives the weighted score $\tilde s=\tr[\tilde O\,\Ecal(\tilde\rho)]$. For a GP channel this is the success probability of the original test on $\Ecal^\Theta$. Without $\Theta$, this is the time reversal of information-processing tasks of Ref.~\cite{chiribella22}. Each such test corresponds to a product operator $T$ (App.~\ref{app:productscores}), so for finite $\Lambda$ Eq.~\eqref{eq:testratio} gives
\begin{equation}\label{eq:scoreratio}
  e^{-\Lambda}\,\tilde s\;\le\;s\;\le\;e^{\Lambda}\,\tilde s .
\end{equation}

For classical channels these tests already attain the maximum. For quantum channels, even the best choice of input state and output measurement can give a smaller ratio than a joint measurement on the output and a reference. Consider a qubit at $\Gamma=\id/2$ with $\Theta=K$, and the equal mixture of a quarter turn about the $y$ axis and the completely depolarising channel. The largest ratio is $3$ for tests that prepare an input and measure only the output, and $5$ for a joint measurement on the output and a reference (App.~\ref{app:productscores}).

Equation~\eqref{eq:scoreratio} also holds for a task made of several tests and scored by the worst of them. For the motor of Sec.~\ref{sec:motor}, the worst score, called the accuracy of the task, is $p$ for stepping forward from every position, and $q$ for the reversed task of stepping back. A degenerate qubit battery that implements the motor therefore needs a bias of at least $\log(p/q)$, its full cost. In App.~\ref{app:productscores} we compare this bound with the one of Ref.~\cite{chiribella22}, where the accuracy of a task is limited by the number of clean qubits supplied.

\section{Discussion}\label{sec:discussion}

We have shown that the arrow of time of a Gibbs-preserving process has a price. To implement the process with a single interaction that obeys detailed balance, we have to provide an additional resource that supplies the missing direction in time. We have proved that this resource can be stored in a degenerate qubit battery with biased populations, and that the least bias is the max-relative entropy between the Choi states of the channel and its physical reverse.
The equilibrium distribution of the system carries no trace of this resource, so in the Gibbs-preserving model every such process is free. It appears only when we ask which of two configurations came first, as in the toy car example of Fig.~\ref{fig:photoorder}.

The bias is a different resource from work, although a max-relative entropy also bounds the work dissipated in a single run~\cite{yungerhalpern18}. In units of $k_BT$ it plays the role of a difference of chemical potentials, which says how hard the battery must push the system in one direction, not how much fuel it must contain. It is also not used up in the usual way, by bringing the battery closer to its thermal state.
In our construction the interaction consumes instead the independence of the battery from the system, since afterwards the battery remembers which direction it selected. Each independent use therefore needs a fresh bias, which has to be priced again.

For multiple parallel implementations, the price depends on the error we allow for the whole process. The costs of exact implementations add, but if we allow any fixed positive error, a finite bias is enough for any number of uses. If we ask for the error to decrease exponentially as $e^{-nr}$ for $n$ uses, the cost per use tends to $r$ up to the relative entropy $D$ of the forward and reversed Choi states, which for a classical process is the mean entropy production per use.

The cost of a process can be measured in a laboratory, by observing the outputs of a device that implements the process together with a record of its inputs. It is not even necessary to produce the physical reverse, since the probabilities of the device running forward are enough. Experiments that resolve the steps of single molecular motors~\cite{carter05,toyabe10}, or that probe the dynamics of nuclear spins and superconducting qubits~\cite{batalhao15,harrington19}, could therefore estimate the price. For a motor, comparing this estimate with the chemical affinity that drives it, as in Sec.~\ref{sec:motor}, would show how close natural and synthetic machines run to this limit.

These results add to the study of the thermodynamic arrow of time~\cite{feng08,parrondo09,roldan10,roldan15}. While previous results focus on the entropy production, we go beyond it and highlight the cost of the direction of a process in time. This cost measures the \emph{direction} of the arrow rather than its \emph{magnitude}, since slowing the motor down leaves our price unchanged while the entropy production vanishes. We expect this distinction to shed new light on the resources required to perform thermodynamic tasks, possibly showcasing additional properties of novel, as well as previously studied, physical scenarios.

\begin{acknowledgments}
We thank Ludovico Lami for insightful discussions and feedback on this work, and Gaia Sammartino for the hand-drawn artwork in Figs.~\ref{fig:photoorder}, \ref{fig:engineer}, and~\ref{fig:motor}.

We used ChatGPT Sol and Claude Opus to search the literature, revise the text, and help construct the proof-of-principle examples in Apps.~\ref{app:samecharge} and~\ref{app:examples}. The results are our own, and we take full responsibility for the content of this paper.
\end{acknowledgments}

\bibliography{bibliography}

\appendix
\onecolumngrid
\section{Time reversal}\label{app:theta}

We show how to transform a channel so that reversal by an admissible $\Theta$ becomes reversal by complex conjugation for the transformed channel. We then compare the physical reverse with retrodiction for free evolution, derive detailed balance from a microreversible thermal interaction, and prove the Choi identity of Proposition~\ref{prop:thetarev}.

\subsection{Admissible time reversals}

Time reversal is represented by an antiunitary operator~\cite{wigner32}, and the admissible ones (Sec.~\ref{sec:setup}) are those that commute with the Hamiltonian, $[\Theta,H]=0$, and square to $\pm\id$. Fix an energy eigenbasis and let $K$ denote complex conjugation in this basis. We write $\overline{X}=KXK$ for the entrywise complex conjugate of $X$. Every antiunitary can be written $\Theta=VK$ with $V=\Theta K$ unitary. In this basis
\begin{equation}
  \Theta X\Theta^{-1}=V\overline XV^\dagger,\qquad [\Theta,H]=0\iff[V,H]=0,\qquad \Theta^2=V\overline{V}.
\end{equation}
The factor $V$ depends on the energy eigenbasis chosen to define $K$.

\paragraph{The sign $+1$: a real gauge.} Let $\Theta^2=+\id$. For any $\psi$ in an energy eigenspace, the vectors $\psi+\Theta\psi$ and $i(\psi-\Theta\psi)$ are fixed by $\Theta$, lie in the same eigenspace, and recover $\psi$,
\begin{equation}
  \psi=\tfrac12(\psi+\Theta\psi)-\tfrac i2\,i(\psi-\Theta\psi),
\end{equation}
so the fixed vectors span every eigenspace. Their inner products are real, so Gram--Schmidt turns a spanning set of fixed vectors into an orthonormal basis of fixed vectors. In such an energy eigenbasis $\Theta=K$. At a nondegenerate Hamiltonian this simply says that $\Theta$ acts on each eigenvector by a phase, which can be absorbed by rephasing.

Any two admissible time reversals with $\Theta^2=+\id$ are related by a unitary commuting with $H$, $\Theta'=W\Theta W^\dagger$. The detailed-balanced channels and the time asymmetry then transform as
\begin{equation}
  \DB_{\Theta'}=\big\{\mathrm{Ad}_W\circ\Ecal\circ\mathrm{Ad}_{W^\dagger}:\Ecal\in\DB_\Theta\big\},\qquad
  \delta_{\max}^{\Theta'}(\Ecal)=\delta_{\max}^{\Theta}\big(\mathrm{Ad}_{W^\dagger}\circ\Ecal\circ\mathrm{Ad}_W\big).
\end{equation}
Changing the phases of the basis vectors changes the matrix representations of a fixed $\Theta$ and a fixed observable together. Their physical parity stays the same. Choosing a different antiunitary while holding the observable fixed can change its parity and hence the detailed balance of a given channel. Appendix~\ref{sec:spiral} illustrates this distinction for $K$ and $\sigma_zK$.

\paragraph{The sign $-1$: Kramers.} If $\Theta^2=-\id$, no nonzero vector is fixed by $\Theta$, since $\Theta\psi=\psi$ would give $\Theta^2\psi=\psi$. For a unit vector $\psi$ in an eigenspace of $H$, antiunitarity gives
\begin{equation}
  \braket{\psi}{\Theta\psi}=\overline{\braket{\Theta\psi}{\Theta^2\psi}}=-\overline{\braket{\Theta\psi}{\psi}}=-\braket{\psi}{\Theta\psi},
\end{equation}
so $\Theta\psi\perp\psi$, and the span of $\{\psi,\Theta\psi\}$ and its orthogonal complement in the eigenspace are both invariant. Recursively, every eigenspace is even dimensional, which is Kramers degeneracy~\cite{kramers30}, and has an orthonormal basis of pairs $\{\psi_j,-\Theta\psi_j\}$, in which $\Theta=\bigoplus_j(i\sigma_y)K$. A Kramers time reversal requires a degenerate Hamiltonian, and on a qubit with $\Gamma=\id/2$ it is $\Theta=e^{i\phi}(i\sigma_y)K$.

\paragraph{Reduction to complex conjugation.} For $\Theta=VK$ of either sign, define
\begin{equation}
  \mathcal T_{V}(\Ecal)\coloneqq\Ecal\circ\mathrm{Ad}_{V}.
\end{equation}
This is a bijection of channels that preserves complete positivity, trace preservation and Gibbs preservation, the last because $[V,\Gamma]=0$. It intertwines the two reversals,
\begin{equation}
  \mathcal T_{V}(\Ecal^\Theta)=\mathcal T_{V}(\Ecal)^K .
\end{equation}
By Eq.~\eqref{eq:thetafactor} below, the left side is $\mathrm{Ad}_V\circ\overline{\hat\Ecal}$. The KMS dual of $\Ecal\circ\mathrm{Ad}_V$ is $\mathrm{Ad}_{V^\dagger}\circ\hat\Ecal$, so the right side is $\mathrm{Ad}_{V^T}\circ\overline{\hat\Ecal}$, and the two agree because $V\overline V=\pm\id$ gives $V^T=\pm V$. Thus $\Ecal$ is detailed balanced under $\Theta$ exactly when $\mathcal T_{V}(\Ecal)$ is detailed balanced under $K$. The input unitary preserves $\Gamma$, so it acts by a unitary on the reference leg of the Choi state. The two comparisons therefore have the same $\delta_{\max}$ and, for GP channels, the same cost.

\paragraph{Non-scalar squares.} On a system containing both integer and half-integer angular momenta, an antiunitary commuting with $H$ can satisfy
\begin{equation}
  \Theta^2=W,\qquad W=P_+-P_-,
\end{equation}
where $P_\pm$ are the projectors onto the two sectors. The reversal then squares to
\begin{equation}
  \Ecal\mapsto\mathrm{Ad}_W\circ\Ecal\circ\mathrm{Ad}_W,
\end{equation}
so it is an involution on a channel if and only if the channel commutes with $\mathrm{Ad}_W$. We call such channels \emph{univalent}; they are the channels that respect the univalence superselection rule~\cite{wick52} (see also Ref.~\cite{bartlett07}). Every detailed-balanced channel is univalent.

The lower bound of Proposition~\ref{prop:converse} holds for every dilation. For a univalent GP target, reversing twice fixes its Choi state. Reversal therefore exchanges the two branch operators $X$ and $X^R$ of Proposition~\ref{prop:achiev}, and the same dilation works at every positive bias allowed by Theorem~\ref{thm:main}. At zero cost the target itself is detailed balanced and a trivial battery suffices to implement it. A channel that is not univalent cannot be implemented with any battery whose time reversal squares to $\pm\id$, because a detailed-balanced dilation is invariant under the square of its reversal, which is conjugation by $W\otimes\id$, so every reduction of it commutes with $\mathrm{Ad}_W$. Its cost is therefore infinite, even when $\delta_{\max}$ is finite.

\subsection{Retrodiction and the physical reverse}\label{sec:tworeversals}

Free evolution is its own physical reverse, so it is detailed balanced at every time. Theorem~\ref{thm:main} also holds with retrodiction alone as the reversal. The converse uses only that the reversal acts on Choi states as an order-preserving involution that acts on each subsystem separately, commutes with the partial trace over a subsystem and preserves the Gibbs marginals. For achievability, the flip dilation of Proposition~\ref{prop:achiev}, with $\Theta_A=K$ and every physical reverse replaced by the retrodictive one, is invariant under this reversal. The cost of free evolution would then be infinite whenever $e^{-2iHt}$ is not a scalar multiple of the identity.

The retrodictive reverse is the KMS dual $\hat\Ecal$ of Eq.~\eqref{eq:kms}, which for a GP channel is the Petz recovery map~\cite{petz86,petz88} and, for classical channels, Bayes' rule~\cite{buscemi21}; it also underlies retrodiction-based fluctuation theorems and entropy production~\cite{aw21,bai26a}. It satisfies the axioms for retrodiction of Ref.~\cite{parzygnat23}, which include compatibility with sequential and parallel composition and the inversion of unitary channels, and it has recently been shown to be the only assignment, defined at all reference states at once, that satisfies them~\cite[Thm.~1]{surace26}. It is the adjoint of $\Ecal$ for the inner product $\langle X,Y\rangle_\Gamma\coloneqq\tr[X^\dagger\Gamma^{-1/2}Y\Gamma^{-1/2}]$, so its fixed points are the channels that are self-adjoint for this inner product, the KMS-symmetric channels, and on Choi states it acts as $\tchoi\mapsto\F\tchoi^T\F$ [Eq.~\eqref{eq:kmschoi}]. It was used to define the time reversal of a quantum operation, with detailed balance as invariance under it~\cite{crooks08}.

The physical reverse $\Ecal^\Theta$ used in this paper combines retrodiction with time reversal, which changes the sign of time-odd quantities. It is written at the Kraus level in Ref.~\cite{manzano15}. When every channel of a quantum Markov semigroup equals its own physical reverse, the semigroup obeys \emph{standard quantum detailed balance with time reversal} (SQDB-$\theta$)~\cite{fagnola10}. In that paper, $\theta$ denotes the time reversal operator, which we write as $\Theta$, and $\theta^2=\id$. Here we impose the condition on an individual channel, whether or not it belongs to a semigroup, and also allow $\Theta^2=-\id$. The physical reverse sends a Gibbs-preserving unitary channel $\mathrm{Ad}_U$ to $\mathrm{Ad}_{\Theta U^\dagger\Theta^{-1}}$ rather than to its inverse, so the characterisation of Ref.~\cite{surace26} does not apply to it. In the real gauge the two act on Choi states as $\F\tchoi^T\F$ and $\F\tchoi\F$, so they differ only by a complex conjugation; they agree on classical channels and can differ on coherences.

When the Gibbs state is nondegenerate, the GP unitary channels are the conjugations by diagonal unitaries $U=\mathrm{diag}(e^{i\varphi_n})$, which include the free evolutions $e^{-iHt}$. Every one of them is detailed balanced with respect to $\Theta$, because $\Theta$ conjugates every diagonal unitary to its inverse, as it does $e^{-iHt}$ to $e^{iHt}$, and this undoes the adjoint taken by retrodiction. Without $\Theta$, only those with $\varphi_m-\varphi_n\in\pi\mathbb Z$ are KMS symmetric, and by Proposition~\ref{prop:kraus} all others would have infinite cost. At the level of generators, retrodiction sends $-i[H,\cdot\,]$ to $+i[H,\cdot\,]$, whereas the physical reverse leaves it unchanged. The standard quantum detailed balance condition without $\theta$ avoids the problem by exempting a Hamiltonian term~\cite{fagnola10}, and at $\theta^2=\id$ SQDB-$\theta$ is our relation, with no exemption. If a Lindblad generator admits a thermodynamically consistent special representation with vanishing entropy production rate, its semigroup satisfies standard quantum detailed balance~\cite{tong26}. For an irreducible channel, the KMS detailed balance condition of Ref.~\cite{benoist25} holds if and only if there exist an informationally complete instrument for the channel and a suitable local reversal for which the entropy production rate of the measurement record vanishes. At infinite temperature, the reversal of quantum processes has been derived from operational axioms, and it is the adjoint or the transpose, up to unitaries~\cite{chiribella22a}; our reversal is the finite-temperature version of the transpose, with the unitary restricted by $V\overline{V}=\pm\id$. That the transpose variant of the Petz map with Gibbs reference states satisfies those axioms on GP channels is noted in Appendix~A of Ref.~\cite{chiribella22a} (see also Ref.~\cite{chiribella21a}).

\subsection{Microreversible thermal operations}\label{sec:microrev}

A thermal operation is a channel $\mathcal O_U(\rho)=\tr_E[U(\rho\otimes\Gamma_E)U^\dagger]$, where $\Gamma_E$ is the Gibbs state of a bath at the same temperature and $U$ conserves the total energy, $[U,H\otimes\id+\id\otimes H_E]=0$~\cite{janzing00,horodecki13,brandao13}. The interaction is microreversible if $\Theta U\Theta^{-1}=U^\dagger$ with $\Theta=\Theta_S\otimes\Theta_E$, as for $U=e^{-iH_{\rm tot}t}$ with a total Hamiltonian that is even under time reversal. The proof below needs only $\Theta U\Theta^{-1}=\eta\,U^\dagger$ for a phase $\eta$. Applying $\Theta$ twice gives
\begin{equation}
  \Theta^2U\Theta^{-2}=\bar\eta\,\big(\Theta U\Theta^{-1}\big)^\dagger=\bar\eta^{\,2}U,
\end{equation}
so $\eta=\pm1$ because $\Theta^2=\pm\id$. The two signs impose the same condition on states, $\mathrm{Ad}_{\Theta U\Theta^{-1}}=\mathrm{Ad}_{U^\dagger}$, but $\eta=-1$ does not arise from a generator that is even under time reversal.

\begin{proposition}\label{prop:tomicrorev}
Let $\Theta_S$ and $\Theta_E$ be admissible, each with either sign of its square, and let $U$ conserve energy and satisfy $\Theta U\Theta^{-1}=\eta U^\dagger$ with $\eta=\pm1$. Then $\mathcal O_U$ is detailed balanced. The Hamiltonians may be degenerate.
\end{proposition}

\begin{proof}
Energy conservation gives $[U,\Gamma\otimes\Gamma_E]=0$. Writing out the adjoint of $\mathcal O_U$ and using this commutation, we find that the KMS dual is
\begin{equation*}
  \hat{\mathcal O}_U(X)=\tr_E[U^\dagger(X\otimes\Gamma_E)U].
\end{equation*}
For the physical reverse we need $\Theta_S\hat{\mathcal O}_U(\Theta_S^{-1}X\Theta_S)\Theta_S^{-1}$. Since $\Theta_E^{-1}\Gamma_E\Theta_E=\Gamma_E$, the operator $\Theta_S^{-1}X\Theta_S\otimes\Gamma_E$ equals $\Theta^{-1}(X\otimes\Gamma_E)\Theta$, and the partial trace satisfies
\begin{equation*}
  \Theta_S\tr_E[Z]\Theta_S^{-1}=\tr_E[\Theta Z\Theta^{-1}],
\end{equation*}
because $\Theta=(V_S\otimes V_E)K$ with $K$ taken in a product eigenbasis and $V_E$ cancels under $\tr_E$. Hence
\begin{equation}
  \mathcal O_U^\Theta(X)=\tr_E\big[(\Theta U^\dagger\Theta^{-1})(X\otimes\Gamma_E)(\Theta U\Theta^{-1})\big]=\eta^2\,\tr_E\big[U(X\otimes\Gamma_E)U^\dagger\big]=\mathcal O_U(X),
\end{equation}
where we used $\Theta U^\dagger\Theta^{-1}=(\Theta U\Theta^{-1})^\dagger=\eta U$.
\end{proof}

The proof uses energy conservation to pass the Gibbs weights through $U$, and microreversibility to undo the adjoint taken by the KMS dual. The second hypothesis cannot be dropped, because energy conservation alone still permits directed motion. For the ring motor of Sec.~\ref{sec:motor}, let $\mathsf T$ move every site one step forward and let three bath levels $\ket j_E$, with Gibbs populations $g_j$, control the step through
\begin{equation}
  U=\sum_j\mathsf T^{s_j}\otimes\ket j\!\bra j_E,\qquad (s_1,s_2,s_3)=(1,-1,0).
\end{equation}
The shifts conserve energy because the sites have equal energies, and tracing out the bath gives
\begin{equation}
  \rho\mapsto\sum_j g_j\,\mathsf T^{s_j}\rho\,\mathsf T^{-s_j},
\end{equation}
which steps forward with probability $g_1$ and backward with probability $g_2$. When time reversal fixes the sites and the bath levels, $\Theta U\Theta^{-1}=U\ne U^\dagger$, so this interaction is not microreversible, and for $g_1\ne g_2$ the bath populations favour one direction. Dephasing in the position basis, which can itself be done microreversibly with an equilibrium register, gives the classical motor channel on every input. Here the controlled shifts supply the preference that our detailed-balanced implementation must draw from the battery.

\subsection{Proof of Proposition~\ref{prop:thetarev}}

The proof has three steps. Retrodiction acts on Choi states as a swapped transpose. The two conjugate-linear maps in \(\Ecal^{\Theta}=\mathrm{Ad}_{\Theta}\circ\hat\Ecal\circ\mathrm{Ad}_{\Theta^{-1}}\) make the reversed map linear, and their complex conjugations undo the transpose. The unitary part $V$ of $\Theta$ then passes through the Gibbs weights, because it commutes with $\Gamma$, and produces the conjugation by $\mathcal V$. The involution property and the marginals follow directly.

All conjugates and transposes below are taken in the energy eigenbasis that defines $K$.

\paragraph{Retrodiction on Choi states.} For operators $A$ on the output and $B$ on the reference, Eq.~\eqref{eq:tchoi} gives
\begin{equation}\label{eq:pairing}
  \tr\big[\tchoi(\Ecal)\,(A\otimes B)\big]
  =\sum_{n,n'}\sqrt{\gamma_n\gamma_{n'}}\,\tr\big[A\,\Ecal(\ket n\!\bra{n'})\big]\,\bra{n'}B\ket n
  =\tr\big[A\,\Ecal\big(\Gamma^{1/2}B^T\Gamma^{1/2}\big)\big],
\end{equation}
where the last step uses
\begin{equation*}
  \Gamma^{1/2}B^T\Gamma^{1/2}=\sum_{n,n'}\sqrt{\gamma_n\gamma_{n'}}\,\bra{n'}B\ket n\,\ket n\!\bra{n'} .
\end{equation*}
Since products $A\otimes B$ span all operators, this pairing determines $\tchoi(\Ecal)$. We apply it to the KMS dual~\eqref{eq:kms}. The three steps below use the definition~\eqref{eq:kms}, in which $\Gamma^{-1/2}$ cancels $\Gamma^{1/2}$, cyclicity of the trace, and the defining property of the adjoint, $\tr[\Ecal^\dagger(Y)Z]=\tr[Y\,\Ecal(Z)]$, valid for Hermiticity-preserving $\Ecal$:
\begin{align}
  \tr\big[A\,\hat\Ecal\big(\Gamma^{1/2}B^T\Gamma^{1/2}\big)\big]
  &=\tr\big[A\,\Gamma^{1/2}\,\Ecal^\dagger(B^T)\,\Gamma^{1/2}\big]\nonumber\\
  &=\tr\big[\Ecal^\dagger(B^T)\,\Gamma^{1/2}A\,\Gamma^{1/2}\big]\nonumber\\
  &=\tr\big[B^T\,\Ecal\big(\Gamma^{1/2}A\,\Gamma^{1/2}\big)\big].
\end{align}
The last expression is the pairing~\eqref{eq:pairing} for $\Ecal$ with the roles of $A$ and $B$ exchanged and transposed, $\tr[\tchoi(\Ecal)(B^T\otimes A^T)]$. Since $\tr[X(B^T\otimes A^T)]=\tr[X^T(B\otimes A)]$ and $B\otimes A=\F(A\otimes B)\F$, we obtain
\begin{equation}\label{eq:kmschoi}
  \tchoi(\hat\Ecal)=\F\,\tchoi(\Ecal)^T\,\F=\F\,\overline{\tchoi(\Ecal)}\,\F .
\end{equation}
The two expressions agree because the Choi state is Hermitian. The transpose comes from the adjoint and the swap exchanges input and output.

\paragraph{The two antiunitaries.} Writing $\Theta=VK$ and $\Theta^{-1}=KV^\dagger$, the action of $\Theta$ on operators is
\begin{equation}
  \Theta X\Theta^{-1}=V\,\overline X\,V^\dagger,\qquad
  \Theta^{-1}X\Theta=\overline{V^\dagger XV}=V^T\,\overline X\,\overline{V} .
\end{equation}
Both maps are antilinear. Substituting into the definition of the physical reverse,
\begin{equation}
  \Ecal^\Theta(X)=V\;\overline{\hat\Ecal\big(V^T\overline X\,\overline{V}\big)}\;V^\dagger
  =V\;\overline{\hat\Ecal}\big(V^\dagger XV\big)\;V^\dagger,
  \qquad \overline{\hat\Ecal}(Y)\coloneqq \overline{\hat\Ecal(\overline Y)},
\end{equation}
where the second equality uses $\overline{V^T}=V^\dagger$. Hence
\begin{equation}\label{eq:thetafactor}
  \Ecal^\Theta=\mathrm{Ad}_{V}\circ\overline{\hat\Ecal}\circ\mathrm{Ad}_{V^\dagger},
  \qquad \mathrm{Ad}_W(X)\coloneqq WXW^\dagger .
\end{equation}
The map $\overline{\hat\Ecal}$ is linear, since it conjugates twice. When $\hat\Ecal$ is a channel, so is $\overline{\hat\Ecal}$: its Choi state is the entrywise conjugate of that of $\hat\Ecal$, which has the same spectrum, and conjugation preserves the trace. Since the weights $\sqrt{\gamma_n\gamma_{n'}}$ are real, Eq.~\eqref{eq:kmschoi} gives
\begin{equation}\label{eq:conjchoi}
  \tchoi\big(\overline{\hat\Ecal}\big)=\overline{\tchoi(\hat\Ecal)}=\F\,\tchoi(\Ecal)\,\F .
\end{equation}
The complex conjugation from the antiunitaries has removed the transpose.

\paragraph{The unitary part of $\Theta$.} For any linear map $\mathcal Q$ we show
\begin{equation}\label{eq:adchoi}
  \tchoi\big(\mathrm{Ad}_V\circ\mathcal Q\circ\mathrm{Ad}_{V^\dagger}\big)
  =(V\otimes\overline{V})\;\tchoi(\mathcal Q)\;(V\otimes\overline{V})^\dagger .
\end{equation}
Expanding $V^\dagger\ket k=\sum_j\overline{V}_{kj}\ket j$, we find that the left-hand side is
\begin{equation}
  \sum_{k,k'}\sqrt{\gamma_k\gamma_{k'}}\;V\,\mathcal Q\big(V^\dagger\ket k\!\bra{k'}V\big)V^\dagger\otimes\ket k\!\bra{k'}
  =\sum_{j,j'}\sum_{k,k'}\sqrt{\gamma_k\gamma_{k'}}\;\overline{V}_{kj}\,V_{k'j'}\;
   V\,\mathcal Q\big(\ket j\!\bra{j'}\big)V^\dagger\otimes\ket k\!\bra{k'} .
\end{equation}
Because $[V,\Gamma]=0$, the entry $V_{kj}$ vanishes unless $\gamma_k=\gamma_j$, so the weight $\sqrt{\gamma_k\gamma_{k'}}$ may be replaced by $\sqrt{\gamma_j\gamma_{j'}}$. The sums over $k$ and $k'$ then act on the reference factor alone, and $\sum_k\overline{V}_{kj}\ket k=\overline{V}\ket j$ turns $\ket j\!\bra{j'}$ into $\overline{V}\ket j\!\bra{j'}\overline{V}^\dagger$. The result is Eq.~\eqref{eq:adchoi}. Combining Eqs.~\eqref{eq:thetafactor}, \eqref{eq:conjchoi} and~\eqref{eq:adchoi} with $\mathcal Q=\overline{\hat\Ecal}$ gives Eq.~\eqref{eq:rtheta}.

\paragraph{Involution.} The swap exchanges the two tensor factors, $\F\mathcal V\F=\overline{V}\otimes V$, so
\begin{equation}
  (\mathcal V\F)^2=\mathcal V\,(\F\mathcal V\F)
  =(V\otimes\overline{V})(\overline{V}\otimes V)
  =W\otimes\overline W,\qquad W=V\overline{V}=\Theta^2 ,
\end{equation}
since $\overline W=\overline{V}V$. For $\Theta^2=\pm\id$ this square equals the identity, so reversing twice restores every Choi operator. For general $W$ it restores those Choi operators that commute with $W\otimes\overline W$. In either case, unitary conjugation preserves positivity.

\paragraph{Marginals.} Conjugation by $\mathcal V=V\otimes\overline{V}$ acts on each factor separately, and the swap exchanges the partial traces, so
\begin{equation}
  \tr_{\rm out}\tchoi^R=\overline{V}\,\tr_{\rm ref}[\tchoi]\,\overline{V}^\dagger
  =\overline{V}\,\Ecal(\Gamma)\,\overline{V}^\dagger,
  \qquad
  \tr_{\rm ref}\tchoi^R=V\,\tr_{\rm out}[\tchoi]\,V^\dagger .
\end{equation}
If $\Ecal$ is Gibbs preserving, the first marginal is $\overline{V}\Gamma\overline{V}^\dagger=\Gamma$, so the physical reverse is trace preserving. If $\Ecal$ is trace preserving, the second is $V\Gamma V^\dagger=\Gamma$, so the physical reverse is Gibbs preserving. By Eq.~\eqref{eq:rtheta} its Choi state is positive whenever that of $\Ecal$ is, and by the isomorphism of Sec.~\ref{sec:setup} the physical reverse of a GP channel is a GP channel. \hfill$\square$

\section{The optimal construction}\label{app:achiev}

This appendix completes the proof of Proposition~\ref{prop:achiev}, for every bias $L>0$ with $\delta_{\max}(\Ecal)\le L\le\infty$ and every admissible time reversal of the battery, by checking positivity, trace preservation, detailed balance and the reduction in turn. We write $\tchoi=\tchoi(\Ecal)$ and use that $R$ is an involution preserving positivity, with marginals $\tr_{\rm out}\tchoi^R=\overline{V}\,\Ecal(\Gamma)\,\overline{V}^\dagger$ and $\tr_{\rm ref}\tchoi^R=V\,\tr_{\rm out}[\tchoi]\,V^\dagger$ (App.~\ref{app:theta}).

\paragraph{Positivity.} Since $r_0>r_1$, Eq.~\eqref{eq:X} gives $X\ge0$ if and only if
\begin{equation}
  r_1\tchoi^R\le r_0\tchoi .
\end{equation}
At $L=\infty$, where $r_1=0$, this holds with no condition. For $L<\infty$ it reads $\tchoi^R\le e^L\tchoi$. Since $R$ preserves the order and squares to the identity, applying it gives the equivalent inequality on the left below, and the definition of $\delta_{\max}=\Dmax(\tchoi\|\tchoi^R)$ together with $L\ge\delta_{\max}$ gives the chain on the right:
\begin{equation}
  \tchoi^R\le e^L\tchoi\iff\tchoi\le e^L\tchoi^R,\qquad
  \tchoi\le e^{\delta_{\max}}\tchoi^R\le e^L\tchoi^R .
\end{equation}
The same equivalence, at every $L$, shows that $\Dmax(\tchoi\|\tchoi^R)=\Dmax(\tchoi^R\|\tchoi)$. The Choi states $\tchoi(\Kcal_0)=2X$ and $\tchoi(\Kcal_1)=2X^R$ are then positive, so both branches are completely positive.

\paragraph{Trace preservation.} Since $\Ecal$ is trace preserving, $\tr_{\rm out}\tchoi=\Gamma$; since it is Gibbs preserving, $\tr_{\rm out}\tchoi^R=\overline{V}\Gamma\overline{V}^\dagger=\Gamma$. Therefore
\begin{equation}
  \tr_{\rm out}(2X)=\frac{2(r_0-r_1)}{r_0^2-r_1^2}\,\Gamma=\frac{2}{r_0+r_1}\,\Gamma=\Gamma ,
\end{equation}
using $r_0+r_1=2$, so $\Kcal_0$ is trace preserving. For $\Kcal_1$ we need the other marginal of $X$. Gibbs preservation gives $\tr_{\rm ref}\tchoi=\Ecal(\Gamma)=\Gamma$ and trace preservation gives $\tr_{\rm ref}\tchoi^R=V\Gamma V^\dagger=\Gamma$, so the same computation gives $\tr_{\rm ref}(2X)=\Gamma$ and
\begin{equation}
  \tr_{\rm out}\big[(2X)^R\big]=\overline{V}\,\tr_{\rm ref}(2X)\,\overline{V}^\dagger=\overline{V}\Gamma\overline{V}^\dagger=\Gamma .
\end{equation}
Hence $\Kcal_1$ is trace preserving as well. If $\Ecal$ did not preserve the Gibbs state, $\Kcal_1$ would fail to preserve trace even at $r_1=0$. For a GP target, we measure the battery and, on obtaining outcome $a$, apply $\Kcal_a$ to the system and prepare the battery in the state $\Theta_A\ket{1-a}$. Since both branches are channels, so is $\Mcal$.

\paragraph{Detailed balance.} Write $\Theta_A=V_AK$, with $K$ complex conjugation in the basis in which the purification $\ket{\Psi_{\Gamma_A}}$ of $\Gamma_A=\id/2$ is written. For the eigenbasis $\{\ket a\}$ of $\omega_A$ write $\ket{\bar a}=K\ket a$ and $\ket{\theta_a}=\Theta_A\ket a=V_A\ket{\bar a}$. Then
\begin{equation}
  \ket{\Psi_{\Gamma_A}}=\tfrac1{\sqrt2}\sum_a\ket a\ket{\bar a},
\end{equation}
so on the reference copy of the battery the outcome $a$ appears as $\ket{\bar a}$.

\emph{The Choi state of $\Mcal$.} Write $Y_{SA}=\Ch_{\Gamma\otimes\Gamma_A}(\Mcal)$. The weights of $\Gamma\otimes\Gamma_A$ carry a factor $\sqrt{\tfrac12\cdot\tfrac12}=\tfrac12$, and the battery measurement sends every off-diagonal battery input $\ket a\!\bra{a'}$, $a\ne a'$, to zero. Ordering the systems as $(S_{\rm out}S_{\rm ref})\otimes(A_{\rm out}A_{\rm ref})$, a reordering of the factors in Proposition~\ref{prop:converse},
\begin{align}
  Y_{SA}&=\tfrac12\big[\tchoi(\Kcal_0)\otimes\ket{\theta_1}\!\bra{\theta_1}\otimes\ket{\bar0}\!\bra{\bar0}
  +\tchoi(\Kcal_1)\otimes\ket{\theta_0}\!\bra{\theta_0}\otimes\ket{\bar1}\!\bra{\bar1}\big]\nonumber\\
  &=X\otimes\ket{\theta_1}\!\bra{\theta_1}\otimes\ket{\bar0}\!\bra{\bar0}
  +X^R\otimes\ket{\theta_0}\!\bra{\theta_0}\otimes\ket{\bar1}\!\bra{\bar1}.
\end{align}

\emph{Invariance under the reversal.} The battery factor of the global reversal is conjugation by $(V_A\otimes\overline{V}_A)\F$. Since $\overline{V}_AV_A=\pm\id$ for $\Theta_A^2=\pm\id$, it acts on the battery vectors as
\begin{equation}
  (V_A\otimes\overline{V}_A)\F\,\ket{\theta_{1-a}}\ket{\bar a}=V_A\ket{\bar a}\otimes\overline{V}_AV_A\ket{\overline{1-a}}=\pm\ket{\theta_a}\ket{\overline{1-a}} .
\end{equation}
It therefore exchanges the two battery projectors in $Y_{SA}$, while $R$ on the system exchanges $X$ and $X^R$, and $Y_{SA}^R=Y_{SA}$.

\emph{The two forms.} If $\Theta_A$ fixes each level, $\ket{\theta_a}\propto\ket a$ and the battery flips. If it exchanges them, $\ket{\theta_{1-a}}\propto\ket a$ and the battery keeps its value, so that the dilation becomes
\begin{equation}\label{eq:stay}
  \Mcal(\rho)=\Kcal_0\big(\bra0\rho\ket0\big)\otimes\ket0\!\bra0
  +\Kcal_1\big(\bra1\rho\ket1\big)\otimes\ket1\!\bra1 .
\end{equation}
For a Kramers qubit ($\Theta_A^2=-\id$), time reversal exchanges the two level projectors in every basis, so the battery always stays in its level. For $\Theta_A^2=\id$ a basis can also be mapped to a different basis, giving intermediate forms of the same dilation.

The form must match the time reversal of the battery. A stay battery made to flip gives the Choi state
\begin{equation}
  X\otimes\ket{\theta_0}\!\bra{\theta_0}\otimes\ket{\bar0}\!\bra{\bar0}+X^R\otimes\ket{\theta_1}\!\bra{\theta_1}\otimes\ket{\bar1}\!\bra{\bar1},
\end{equation}
in which reversal fixes each battery projector. Detailed balance would therefore require $X=X^R$. Since $X-X^R=(\tchoi-\tchoi^R)/(r_0-r_1)$, this means $\Ecal\in\DB$. The same holds for a flip battery left in its level as in Eq.~\eqref{eq:stay}.

\paragraph{Reduction.} The battery state is diagonal, so the reduced channel is $\tfrac12(r_0\Kcal_0+r_1\Kcal_1)$. Its Choi state is $r_0X+r_1X^R$, and with $X^R=(r_0\tchoi^R-r_1\tchoi)/(r_0^2-r_1^2)$ the cross terms cancel,
\begin{equation}
  r_0X+r_1X^R=\frac{(r_0^2-r_1^2)\,\tchoi+(r_1r_0-r_0r_1)\,\tchoi^R}{r_0^2-r_1^2}=\tchoi .
\end{equation}

\paragraph{Pure stay batteries.} A stay battery in a pure state implements every GP channel, by Proposition~\ref{prop:achiev} with $L=\infty$, and keeps its state. Conversely, a battery that keeps its marginal state on the Gibbs input, $\tr_S\Mcal(\Gamma\otimes\omega_A)=\omega_A$, implements only GP channels. On this input the battery carries all the initial relative entropy to equilibrium. Write $\tau_{SA}=\Mcal(\Gamma\otimes\omega_A)$, whose marginals are $\Ecal(\Gamma)$ and $\omega_A$. Then
\begin{equation}
  D\big(\Ecal(\Gamma)\|\Gamma\big)+D(\omega_A\|\Gamma_A)\le D(\tau_{SA}\|\Gamma\otimes\Gamma_A)\le D(\omega_A\|\Gamma_A),
\end{equation}
where the first inequality is subadditivity of the entropy, and the second is monotonicity of the relative entropy under $\Mcal$, which fixes $\Gamma\otimes\Gamma_A$. The right side is finite because $\Gamma_A$ has full rank, so $D(\Ecal(\Gamma)\|\Gamma)=0$, that is, $\Ecal\in\GP$.

\section{Batteries outside the degenerate class}\label{app:samecharge}

The inequalities in Eq.~\eqref{eq:walls} bound the population excess and depletion that any battery must supply. For a battery whose Gibbs state has a finite positive temperature $T$, prepared in a state that commutes with it, assign to each level the chemical potential $\mu_a=E^A_a+k_BT\log\omega_a$ of its population, and let $F_A=-k_BT\log Z_A$ be the equilibrium free energy of the battery. With the tightest values $\ell_+=\Dmax(\omega_A\|\Gamma_A)$ and $\ell_-=\Dmax(\Gamma_A\|\omega_A)$,
\begin{equation}
  k_BT\Lambda(\omega_A\|\Gamma_A)=\max_a\mu_a-\min_a\mu_a,\qquad
  k_BT\ell_+=\max_a\mu_a-F_A,\qquad
  k_BT\ell_-=F_A-\min_a\mu_a .
\end{equation}
The spread $k_BT\Lambda$ is the largest affinity that the battery can supply to a single transition, $k_BT\ell_+$ is its excess and $k_BT\ell_-$ its depletion. A target can require a minimum of each, so two batteries with the same total spread can implement different targets. We apply the node bounds derived below to a three-level cycle. For a qubit prepared in a diagonal state we also give a criterion for implementation, and apply it to pure batteries. We write $\Pi_{m,n}=\gamma_nP(m|n)$ for the target's joint probabilities. Its columns sum to $\gamma$, and its rows do as well when the channel preserves the Gibbs state. Throughout this appendix the system's time reversal fixes each classical level projector.

\paragraph{A classical dilation with labels fixed by time reversal.} Suppose time reversal also fixes each battery level. For a classical dilation, write the battery state through its ratios $r_a=\omega_a/\gamma^A_a$, and let $\Pi_{SA}$ be the joint distribution of system and battery of Sec.~\ref{sec:results}. Group $\Pi_{SA}$ into blocks by the battery transition $a\to b$, with entries $\Pi^{(ba)}_{m,n}=[\Pi_{SA}]_{(m,b),(n,a)}$. Then Eq.~\eqref{eq:classconverse} and the battery at equilibrium give
\begin{equation}
  \Pi=\sum_{a,b}r_a\,\Pi^{(ba)},\qquad G=\sum_{a,b}\Pi^{(ba)},
\end{equation}
where $G$ holds the joint probabilities of the initial and final system levels with the battery at equilibrium. For a qubit battery with $r_0>r_1$,
\begin{equation}\label{eq:UV}
  \Pi-r_1G=(r_0-r_1)\,\big(\Pi^{(00)}+\Pi^{(10)}\big),\qquad r_0G-\Pi=(r_0-r_1)\,\big(\Pi^{(01)}+\Pi^{(11)}\big),
\end{equation}
and detailed balance of the dilation, $\Pi_{SA}=\Pi_{SA}^T$, makes $\Pi^{(00)}$ and $\Pi^{(11)}$ symmetric and $\Pi^{(01)}=(\Pi^{(10)})^T$. In particular $r_1G\le\Pi\le r_0G$ entrywise, and $G$ is a symmetric matrix whose columns sum to $\gamma$.

\paragraph{Bounds for an arbitrary battery.} For a dilation with a battery of any dimension, any admissible $\Theta_A$ and any state, energy coherence allowed, the inequalities~\eqref{eq:walls} give
\begin{equation}
  G=G^R\ge0,\qquad e^{-\ell_-}G\le\tchoi(\Ecal)\le e^{\ell_+}G .
\end{equation}
Here $G$ is the Choi state of the channel obtained with the battery at equilibrium, so $\tr_{\rm out}G=\Gamma$. If the battery state does not have full rank, then $\ell_-=\infty$, and with $e^{-\ell_-}=0$ only the upper bound remains. Dephasing both legs in the basis of the classical levels maps $\tchoi(\Ecal)$ to the diagonal operator with entries $\Pi_{m,n}$, preserves both inequalities and the marginal, and commutes with $R$ because $V$ is diagonal. On diagonal operators $R$ is the transpose of the joint distribution, so the diagonal of $G$ is a symmetric nonnegative matrix, again called $G$, whose columns sum to $\gamma$ and which satisfies
\begin{equation}\label{eq:dephasedwalls}
  e^{-\ell_-}\,G\;\le\;\Pi\;\le\;e^{\ell_+}\,G\qquad\text{entrywise.}
\end{equation}

\paragraph{Node bounds.} Since $G$ is symmetric, $\Pi^T$ satisfies the same bounds, so $\max\{\Pi,\Pi^T\}\le e^{\ell_+}G$ and $e^{-\ell_-}G\le\min\{\Pi,\Pi^T\}$ entrywise. Summing column $n$ gives, for every battery,
\begin{equation}\label{eq:nodebounds}
  e^{\ell_+}\ge\max_n\frac1{\gamma_n}\sum_m\max\{\Pi_{m,n},\Pi_{n,m}\},\qquad
  e^{-\ell_-}\le\min_n\frac1{\gamma_n}\sum_m\min\{\Pi_{m,n},\Pi_{n,m}\}.
\end{equation}

\paragraph{Qubit batteries in diagonal states.} For a qubit battery in a diagonal state whose time reversal fixes its levels, and a classical target, the inequalities~\eqref{eq:dephasedwalls} are also sufficient.

\begin{lemma}\label{lem:twolevel}
Let $A$ be a qubit battery whose Gibbs state and state are diagonal in a basis in which $\Theta_A$ is complex conjugation, with ratios $r_0>r_1\ge0$. It implements the classical channel with joint distribution $\Pi$ if and only if there is a symmetric nonnegative matrix $G$ with columns summing to $\gamma$ and $r_1G\le\Pi\le r_0G$ entrywise.
\end{lemma}

\begin{proof}
\emph{Necessity.} Here $e^{\ell_+}=r_0$ and $e^{-\ell_-}=r_1$, so this is Eq.~\eqref{eq:dephasedwalls}.

\emph{The two halves of the battery.} Given $G$, put
\begin{equation}
  G_0=\frac{\Pi-r_1G}{r_0-r_1}\ge0,\qquad G_1=\frac{r_0G-\Pi}{r_0-r_1}\ge0,
\end{equation}
so that $\Pi=r_0G_0+r_1G_1$ and $G=G_0+G_1$. Their columns sum to $g\gamma$ and $(1-g)\gamma$ with
\begin{equation}
  g=\frac{1-r_1}{r_0-r_1},
\end{equation}
which is the Gibbs population of level $0$ of the battery, because its ratios satisfy $gr_0+(1-g)r_1=1$. A battery out of equilibrium has $r_1<1<r_0$, so $0<g<1$.

\emph{The four blocks.} It remains to split
\begin{equation}
  G_0=Y_0+X,\qquad G_1=X^T+Y_1,\qquad Y_0=Y_0^T,\quad Y_1=Y_1^T,\quad X,Y_0,Y_1\ge0 .
\end{equation}
The blocks $\Pi^{(00)}=Y_0$, $\Pi^{(10)}=X$, $\Pi^{(01)}=X^T$ and $\Pi^{(11)}=Y_1$ then form a symmetric joint distribution of system and battery whose columns sum to $\gamma_n\,g$ and $\gamma_n(1-g)$, and $\sum_{a,b}r_a\Pi^{(ba)}=r_0G_0+r_1G_1=\Pi$. Here $X$ is the block in which the battery goes from $0$ to $1$, the role it has in Eq.~\eqref{eq:X}.

\emph{The split.} Write $G_0=G_0^{\rm s}+\tfrac12\Delta$ with $G_0^{\rm s}$ symmetric and $\Delta=G_0-G_0^T$. Since $G$ is symmetric, $G_1=G_1^{\rm s}-\tfrac12\Delta$ with $G_1^{\rm s}$ symmetric. Take
\begin{equation}
  X=Z+\tfrac12\Delta,\qquad Z=\min\{G_0^{\rm s},G_1^{\rm s}\}\ \text{entrywise}.
\end{equation}
Then $Y_0=G_0^{\rm s}-Z$ and $Y_1=G_1^{\rm s}-Z$ are symmetric and nonnegative, and $X=\min\{G_0,G_1^T\}\ge0$ because $G_1^T=G_1^{\rm s}+\tfrac12\Delta$.
\end{proof}

\paragraph{The three-level cycle.} A qubit battery whose state commutes with $\Gamma_A$ can implement the following cycle at $\Lambda=\delta_{\max}$ only if $\Gamma_A=\id/2$. The cycle has $\gamma_n=\tfrac13$ and
\begin{equation}
  \Pi=\tfrac1{30}\,\big(7\mathsf T+3\mathsf T^T\big),\qquad \mathsf T_{n+1,n}=1,
\end{equation}
with $\mathsf T$ the cyclic shift, indices modulo $3$ and rows labelled by the output. Each column of $\max\{\Pi,\Pi^T\}$ sums to $\tfrac7{15}$ and each column of $\min\{\Pi,\Pi^T\}$ to $\tfrac15$, so Eq.~\eqref{eq:nodebounds} gives, for every battery,
\begin{equation}
  e^{\ell_+}\ge\tfrac75,\qquad e^{-\ell_-}\le\tfrac35 .
\end{equation}
For a qubit battery in a diagonal state these read $r_0\ge\tfrac75$ and $r_1\le\tfrac35$. Write $k=r_0/r_1=e^\Lambda$.
\begin{itemize}
\item If level $0$, the one with the larger ratio, has Gibbs population $\tfrac14$, normalisation gives
\begin{equation}
  r_0=\frac{4k}{k+3},\qquad r_1=\frac4{k+3},
\end{equation}
and $r_1\le\tfrac35$ holds only for $k\ge\tfrac{11}3$.
\item If level $0$ has Gibbs population $\tfrac34$, then
\begin{equation}
   r_0=\frac{4k}{3k+1}\le\frac43<\frac75
\end{equation}
for every $k$, the pure state ($r_1=0$, $r_0=\tfrac43$) included.
\item At $\Lambda=\delta_{\max}$, $r_0=\tfrac73r_1$, and $r_0\ge\tfrac75$ with $r_1\le\tfrac35$ force $r_0=\tfrac75$ and $r_1=\tfrac35$. Normalisation then fixes the Gibbs population $g$ of level $0$,
\begin{equation}
  \tfrac75\,g+\tfrac35\,(1-g)=1\quad\Longrightarrow\quad g=\tfrac12 ,
\end{equation}
so $\Gamma_A=\id/2$. For a Gibbs reference with nonzero inverse temperature this requires equal energies. At zero inverse temperature a gapped qubit also has this reference. In either case the battery of Proposition~\ref{prop:achiev}, which needs only the uniform reference, attains the bound.
\end{itemize}

\paragraph{Pure batteries.} A pure battery implements $\Pi$ when no level receives too much net probability. With $x_+=\max\{x,0\}$, the net inflow into level $n$ from the levels that send it more than they receive is
\begin{equation}\label{eq:netinflow}
  N(n)\coloneqq\sum_m\big(\Pi_{n,m}-\Pi_{m,n}\big)_+ .
\end{equation}

\emph{The criterion.} For a qubit with level-fixing time reversal, a pure state on a level of Gibbs population $g$ has $r_0=1/g$ and $r_1=0$. By Lemma~\ref{lem:twolevel} it implements $\Pi$ if and only if there is a symmetric nonnegative $G$ with columns summing to $\gamma$ and
\begin{equation}
  g\,\Pi\le G\iff g\max\{\Pi,\Pi^T\}\le G,
\end{equation}
where the equivalence holds because $G$ is symmetric. Such a $G$ exists if and only if each column of $g\max\{\Pi,\Pi^T\}$ sums to at most $\gamma_n$. Necessity follows by summing the columns, and sufficiency by putting the remainder on the diagonal. Since the columns of $\Pi$ sum to $\gamma$,
\begin{equation}
  \sum_m\max\{\Pi_{m,n},\Pi_{n,m}\}=\gamma_n+N(n),
\end{equation}
and the criterion is
\begin{equation}\label{eq:purebattery}
  g\,N(n)\le(1-g)\,\gamma_n\qquad\text{for every }n.
\end{equation}

\emph{GP targets.} On $\GP$ the rows of $\Pi$ also sum to $\gamma$, so $N(n)\le\sum_m\Pi_{n,m}=\gamma_n$, and every $g\le\tfrac12$ satisfies Eq.~\eqref{eq:purebattery}.

\emph{A channel that requires $g\le\tfrac12$.} Take $\gamma=(\tfrac12,\tfrac3{10},\tfrac15)$ and
\begin{equation}\label{eq:pureexample}
  \Pi=\frac1{10}\begin{pmatrix}2&3&0\\1&0&2\\2&0&0\end{pmatrix},
\end{equation}
rows labelled by the output. Its rows and columns sum to $\gamma$, so the channel is Gibbs preserving, and $N(n)=\tfrac15$ for every $n$. At $n=2$, where $\gamma_2=\tfrac15$, Eq.~\eqref{eq:purebattery} requires $g\le\tfrac12$. For the same column the node bound~\eqref{eq:nodebounds} gives, for every battery,
\begin{equation}
  e^{\ell_+}\ge\frac{\gamma_2+N(2)}{\gamma_2}=2,\qquad\text{so}\qquad \Dmax(\omega_A\|\Gamma_A)\ge\log2 .
\end{equation}

\section{Further examples}\label{app:examples}

A three-level ring and a qubit spiral both cost $\log3$ under detailed balance, although their Faist--Renner work costs vanish. In the ring the bias appears in stationary jumps. In the qubit it appears in the coupling of populations to coherences.

\subsection{A three-level ring}\label{sec:ring}

We take three levels with Gibbs populations $\gamma=(\tfrac12,\tfrac13,\tfrac16)$ and the classical channel whose joint distribution $\Pi_{m,n}=\gamma_nP(m|n)$ is
\begin{equation}\label{eq:ringPi}
  \Pi=\frac1{48}\begin{pmatrix}12&9&3\\7&6&3\\5&1&2\end{pmatrix}.
\end{equation}
The columns sum to $\gamma$, so $P$ is stochastic, and the rows sum to $\gamma$ as well, so the channel is Gibbs preserving and $\CFR=0$. It is not detailed balanced. The stationary current matrix $\Pi-\Pi^T$ has magnitude $\tfrac2{48}$ on every off-diagonal entry, and its signs describe a net probability current of $\tfrac1{24}$ per use around the cycle $0\to2\to1\to0$. The ratios between a jump and its reverse are
\begin{equation}
  \frac{\Pi_{1,0}}{\Pi_{0,1}}=\frac79,\qquad\frac{\Pi_{2,0}}{\Pi_{0,2}}=\frac53,\qquad\frac{\Pi_{1,2}}{\Pi_{2,1}}=3,
\end{equation}
so Eq.~\eqref{eq:deltaclass} gives $\delta_{\max}=\log3$. The price is set by the pair $(1,2)$ alone, where the jump $2\to1$ is three times as likely as its reverse.

We prepare a degenerate flip battery with populations $(\tfrac34,\tfrac14)$. Its ratios, its distance from equilibrium and the operator of Eq.~\eqref{eq:X} are
\begin{equation}
  r_0=\tfrac32,\qquad r_1=\tfrac12,\qquad \Lambda=\log3,\qquad X=\tfrac14\big(3\Pi-\Pi^T\big).
\end{equation}
The two branch distributions in Proposition~\ref{prop:achiev} are $2X$ and $2X^T$. At joint equilibrium the battery flips from $0$ to $1$ with block $X$ and back with block $X^T$, giving a symmetric joint distribution on the six system--battery states. Preparing the biased battery multiplies these blocks by $r_0$ and $r_1$. Summing over the battery now gives $r_0X+r_1X^T=\Pi$. Since $X_{2,1}=0$, the system jump $2\to1$ occurs only on the $0\to1$ battery flip, and its reverse only on the $1\to0$ flip. A smaller positive bias would make $X_{2,1}$ negative in Eq.~\eqref{eq:X}. Proposition~\ref{prop:converse} rules out every dilation below this bias.

The optimal protocol is not unique, and neither is the optimal battery.

\begin{proposition}\label{prop:optimalset}
For the channel~\eqref{eq:ringPi}, consider a qubit battery whose prepared state and Gibbs state are diagonal in a common basis. Let $(g,1-g)$ be its Gibbs populations and suppose the prepared-to-Gibbs ratios $r_a=\omega_a/\gamma^A_a$ satisfy $r_0=3r_1$. A detailed-balanced dilation of the channel with this battery exists if and only if $g\in[\tfrac16,\tfrac7{10}]$. In every classical such dilation in which $\Theta_A$ fixes the two battery levels, as it must for $g\ne\tfrac12$, the only transfer between levels $1$ and $2$ is the jump $2\to1$ while the battery moves from the level it populates above equilibrium ($r_0>1$) to the one it populates below equilibrium ($r_1<1$), together with its reverse.
\end{proposition}

The price is rigid, and so is the coupling of the one pair that sets it; the rest of the protocol, including the battery's Hamiltonian, can vary. In particular the degenerate battery of Proposition~\ref{prop:achiev} is one optimal choice among many. The proof is at the end of this appendix.

\subsection{A qubit spiral}\label{sec:spiral}

A classical channel on two levels fixed by time reversal that preserves the Gibbs state is automatically detailed balanced, because there is no cycle for a current to flow around. Quantum mechanically this is no longer true, and an example is a turn of the Bloch ball about the Gibbs point. We take $\Gamma=\mathrm{diag}(\tfrac35,\tfrac25)$, whose Bloch vector is $r_g=(0,0,\tfrac15)$, and $\Theta=K$, under which $\sigma_y$ is odd while $\sigma_z$, a function of the energy, is even. Another admissible choice, $\sigma_zK$, makes $\sigma_x$ odd instead, and changes which of the channels below are detailed balanced (end of this appendix). Let $\Phi$ be the quarter turn about the $y$ axis through the Gibbs point, contracted by $\tfrac34$,
\begin{equation}\label{eq:spiral}
  \Phi:\ r\ \mapsto\ r_g+\tfrac34\,\mathrm{Rot}_y\big(\tfrac\pi2\big)(r-r_g),
\end{equation}
where $\mathrm{Rot}_y(\tfrac\pi2)$ maps $(x,y,z)$ to $(z,y,-x)$. Some contraction is necessary. For a turn of this kind about a Gibbs point at height $z_0$, complete positivity holds if and only if the contraction factor is at most
\begin{equation}\label{eq:lambdamax}
  \lambda_{\max}(z_0)=\frac{1-|z_0|\sqrt{2-z_0^2}}{1-z_0^2},
\end{equation}
which equals $\tfrac34$ at $z_0=\tfrac15$, the value we take (proof at the end of this appendix). For a displaced Gibbs point this turn mixes populations and coherences and therefore cannot be unitary. A unitary preserving a nondegenerate Gibbs state is diagonal in energy and can rotate the Bloch ball only about the energy axis (App.~\ref{sec:tworeversals}).

The physical reverse $\Phi^\Theta$ is again Gibbs preserving and turns the other way about the same point. Its Choi state at $\Gamma$ has a kernel vector on which $\tchoi(\Phi)$ is positive (below), so by Proposition~\ref{prop:coin} the mixture $\Ecal=\tfrac34\Phi+\tfrac14\Phi^\Theta$ costs $\log3$ and hence breaks detailed balance. It preserves the Gibbs state, so $\CFR(\Ecal)=0$. On the $xz$ plane it acts on $r-r_g$ as a contracting quarter turn, up to a rescaling of the two axes, so its iterates spiral into the Gibbs point, while those of its reverse spiral in the opposite sense (end of this appendix). The populations alone are detailed balanced, as they must be on two levels; the time asymmetry is carried by the circulation between populations and coherences, generated by the time-odd operator $\sigma_y$. Starting from $\ket0$, the two channels produce the same energy populations but opposite signs of $\langle\sigma_x\rangle$.

\subsection{Proofs}

\begin{proof}[Proof of Proposition~\ref{prop:optimalset}]
For $g=\tfrac12$ the battery has bias $\log 3$, and Proposition~\ref{prop:achiev} gives a dilation for every admissible $\Theta_A$. For $g\ne\tfrac12$ time reversal fixes both battery levels, so we can apply Lemma~\ref{lem:twolevel}. We must therefore find the values of $g$ for which a symmetric $G$ satisfies its inequalities and column sums. The pair $(1,2)$ fixes $G_{1,2}$, and column $2$ then fixes the interval.

\emph{The boxes.} Work in units of $\tfrac1{48}$ and put $s=1+2g$. Normalisation of the battery, $gr_0+(1-g)r_1=1$, together with $r_0=3r_1$, gives $r_1=1/s$ and $r_0=3/s$. Since $G$ is symmetric, the inequalities $r_1G\le\Pi\le r_0G$ place each pair of entries in a box,
\begin{equation}
  G_{m,n}=G_{n,m}\in s\,\big[\tfrac13\max(\Pi_{m,n},\Pi_{n,m}),\ \min(\Pi_{m,n},\Pi_{n,m})\big].
\end{equation}

\emph{The interval.} For the pair $(1,2)$, with $\Pi_{1,2}=3$ and $\Pi_{2,1}=1$, the box is the single point $G_{1,2}=s$. Column $2$ of $G$ sums to $8$, and the boxes of its other two entries give
\begin{equation}
  G_{0,2}+G_{2,2}=8-s,\qquad G_{0,2}\in s\big[\tfrac53,3\big],\qquad G_{2,2}\in s\big[\tfrac23,2\big].
\end{equation}
Hence $8-s\in s[\tfrac73,5]$, that is,
\begin{equation}
  s\in\big[\tfrac43,\tfrac{12}5\big]\iff g\in\big[\tfrac16,\tfrac7{10}\big].
\end{equation}

\emph{Every $g$ in the interval.} Conversely, for every $g$ in this interval the boxes and the column sums admit a symmetric $G$, and by Lemma~\ref{lem:twolevel} each such $G$ gives a detailed-balanced dilation. At the two endpoints the matrices
\begin{equation}
  G_{g=\frac16}=\begin{pmatrix}12&8&4\\8&\tfrac{20}3&\tfrac43\\4&\tfrac43&\tfrac83\end{pmatrix},\qquad
  G_{g=\frac7{10}}=\begin{pmatrix}12&8&4\\8&\tfrac{28}5&\tfrac{12}5\\4&\tfrac{12}5&\tfrac85\end{pmatrix}
\end{equation}
satisfy every box and every column sum, and since the constraints are linear in $(G,s)$ the feasible values of $g$ form an interval, which therefore contains $[\tfrac16,\tfrac7{10}]$.

\emph{The coupling of the pair $(1,2)$.} Since $G_{1,2}=G_{2,1}=s$, the left sides of Eq.~\eqref{eq:UV} vanish on this pair,
\begin{equation}
  (\Pi-r_1G)_{2,1}=1-1=0,\qquad (r_0G-\Pi)_{1,2}=3-3=0 .
\end{equation}
Every block is nonnegative, so
\begin{equation}
  \Pi^{(00)}_{2,1}=\Pi^{(10)}_{2,1}=0,\qquad \Pi^{(01)}_{1,2}=\Pi^{(11)}_{1,2}=0 .
\end{equation}
Since $\Theta_A$ fixes the battery levels, $\Pi^{(00)}$ and $\Pi^{(11)}$ are symmetric, which removes their other entry on this pair. The only remaining transfer between levels $1$ and $2$ is $\Pi^{(10)}_{1,2}=s$, the jump $2\to1$ while the battery moves from level $0$ to level $1$, and its transpose $\Pi^{(01)}_{2,1}$.
\end{proof}

\paragraph{The qubit spiral.} With $\mathrm{Rot}_y(\tfrac\pi2)$ as in Eq.~\eqref{eq:spiral}, let $\Phi_\lambda$ be the qubit map $r\mapsto r_g+\lambda\,\mathrm{Rot}_y(\tfrac\pi2)(r-r_g)$ with $r_g=(0,0,z_0)$ and $0\le\lambda\le1$. It fixes $r_g$, so it preserves the Gibbs state whose Bloch vector is $r_g$. A direct computation shows that the characteristic polynomial of its Choi operator $J(\Phi_\lambda)=\sum_{i,j}\Phi_\lambda(\ket i\!\bra j)\otimes\ket i\!\bra j$ is, up to a constant, the product of two quadratics in its variable $\zeta$,
\begin{equation}
  4\zeta^2-4(1\mp\lambda)\zeta-c_\mp,\qquad
  c_-=2\lambda-(1-z_0^2)(1+\lambda^2),\qquad c_+=c_-+4\lambda(\lambda-1).
\end{equation}
The sums of the roots, $1\mp\lambda$, are nonnegative, so all roots are nonnegative if and only if $c_+\le0$ and $c_-\le0$. Since $c_+\le c_-$, this is $c_-\le0$, that is,
\begin{equation}
  (1-z_0^2)\lambda^2-2\lambda+(1-z_0^2)\ge0 .
\end{equation}
The two roots of this quadratic in $\lambda$ are positive with product one, so on $[0,1]$ it holds if and only if $\lambda$ is at most the smaller root, which is $\lambda_{\max}(z_0)$ of Eq.~\eqref{eq:lambdamax} and equals $\tfrac34$ at $z_0=\tfrac15$.

At $z_0=\tfrac15$ and $\lambda=\tfrac34$, in the basis $\ket{00},\ket{01},\ket{10},\ket{11}$ of $S_{\rm out}S_{\rm ref}$,
\begin{equation}
  \tchoi(\Phi)=\frac1{200}\begin{pmatrix}72&-15\sqrt6&36&15\sqrt6\\-15\sqrt6&48&-15\sqrt6&-36\\36&-15\sqrt6&48&15\sqrt6\\15\sqrt6&-36&15\sqrt6&32\end{pmatrix}.
\end{equation}
For $\Theta=K$ the reversal is conjugation by the swap, which exchanges $\ket{01}$ and $\ket{10}$. The vector $v=(-\sqrt6,-3\sqrt6,6,18)$ satisfies
\begin{equation}
  \tchoi(\Phi)^{R}v=0,\qquad \bra v\tchoi(\Phi)\ket v=\tfrac{378}5+\tfrac{1539\sqrt6}{50}>0,
\end{equation}
so the support condition of Proposition~\ref{prop:coin} holds and $\Ecal=\tfrac34\Phi+\tfrac14\Phi^\Theta$ costs $\log3$.

\emph{The reverse map.} Let a GP qubit map act on traceless operators $\tfrac12\,x\cdot\sigma$ by a real matrix $M$. For $\Theta=K$ its reverse fixes $\Gamma$ and acts on them by
\begin{equation}\label{eq:qubitreverse}
  M^\Theta=\Sigma_y\,D_\kappa\,M^{T}D_\kappa^{-1}\,\Sigma_y,\qquad \Sigma_y=\mathrm{diag}(1,-1,1),\qquad D_\kappa=\mathrm{diag}(\kappa^{-1},\kappa^{-1},1),\qquad \kappa=\sqrt{1-z_0^2}=2\sqrt{\gamma_0\gamma_1}.
\end{equation}
The KMS dual is the adjoint of the map for the inner product $\langle X,Y\rangle_\Gamma$ of App.~\ref{sec:tworeversals}, as one sees by writing $\langle X,\Phi(Y)\rangle_\Gamma=\tr[\Phi^\dagger(\Gamma^{-1/2}X^\dagger\Gamma^{-1/2})\,Y]$ and using that $\Phi$ preserves Hermiticity. Traceless operators are those orthogonal to $\Gamma$, so the dual maps them to traceless operators, since the map fixes $\Gamma$. On them the Gram matrix of the Pauli operators is proportional to $\mathrm{diag}(\kappa,\kappa,1)$, so the adjoint replaces $M^{T}$ by $D_\kappa M^{T}D_\kappa^{-1}$, and $\Theta=K$ reverses $\sigma_y$, which is the reflection $\Sigma_y$. To obtain $M^\Theta$, we take the transpose of $M$ in the KMS metric and reflect both the input and the output across the $xz$ plane. At $\Gamma\propto\id$, $\kappa=1$, and the reverse of a rotation is the same rotation about the reflected axis: the inverse rotation when the axis is $y$, the rotation itself when the axis is $x$ or $z$.

For the spiral, $M$ is $\tfrac34$ times the quarter turn and $\kappa=\tfrac{2\sqrt6}5$. By Eq.~\eqref{eq:qubitreverse}, $\Phi^\Theta$ fixes $r_g$ and acts on $r-r_g$ by
\begin{equation}
  (x,y,z)\mapsto\big({-\tfrac34}\kappa^{-1}z,\ \tfrac34y,\ \tfrac34\kappa\,x\big)=\big({-\tfrac{5\sqrt6}{16}}z,\ \tfrac34y,\ \tfrac{3\sqrt6}{10}x\big),
\end{equation}
whereas $\Phi$ acts by $(x,y,z)\mapsto(\tfrac34z,\tfrac34y,-\tfrac34x)$. The two turn the $xz$ plane in opposite senses, and the reverse is the inverse turn with $x$ rescaled by $\kappa^{-1}$ against $z$. Every $\sqrt6$ in this example comes from $\kappa$. On that plane, $\Ecal$ and $\Ecal^\Theta=\tfrac34\Phi^\Theta+\tfrac14\Phi$ act on $r-r_g$ by
\begin{equation}
  \Ecal:(x,z)\mapsto(az,-bx),\qquad \Ecal^\Theta:(x,z)\mapsto(-a'z,b'x),
\end{equation}
with
\begin{equation}
  a=\tfrac9{16}-\tfrac{5\sqrt6}{64},\qquad b=\tfrac9{16}-\tfrac{3\sqrt6}{40},\qquad a'=\tfrac{15\sqrt6}{64}-\tfrac3{16},\qquad b'=\tfrac{9\sqrt6}{40}-\tfrac3{16}.
\end{equation}
All four numbers lie in $(0,1)$, so the iterates of $\Ecal$ and of $\Ecal^\Theta$ spiral into $r_g$ in opposite senses.

The even mixture $\tfrac12(\Phi+\Phi^\Theta)$ is detailed balanced and acts on the $xz$ plane by
\begin{equation}
  (x,z)\mapsto(\alpha z,\alpha' x),\qquad \alpha=\tfrac12\big(\tfrac34-\tfrac{5\sqrt6}{16}\big),\qquad \alpha'=\tfrac12\big(\tfrac{3\sqrt6}{10}-\tfrac34\big).
\end{equation}
Both coefficients are nonzero, so it turns populations into coherences and is not covariant under time translations. Now keep this channel fixed and choose the admissible time reversal $\Theta'=\sigma_zK$, which makes $\sigma_x$ odd instead of $\sigma_y$. By Eq.~\eqref{eq:thetafactor} with $V=\sigma_z$, the reverse for $\Theta'$ of a channel that is its own reverse for $K$ is its conjugate by $\mathrm{Ad}_{\sigma_z}$, which reverses the $x$ and $y$ axes and fixes $r_g$. On the $xz$ plane this conjugate acts by $(x,z)\mapsto(-\alpha z,-\alpha' x)$, which differs from the even mixture because $\alpha$ and $\alpha'$ are nonzero. For this fixed channel the cost is zero under $K$ and positive under $\sigma_zK$.

\section{Consequences of the cost formula}\label{app:extensions}

We derive the support condition for finite cost, a bound on the cost of mixing a channel with its reverse, additivity, and the cost of a pair of channels at opposite fields. We also give the covariant implementation and the trace identities for the measurement protocol of Sec.~\ref{sec:consequences}, and show that composing detailed-balanced channels can break detailed balance. The Onsager--Casimir case reduces to Theorem~\ref{thm:main} by applying it to a doubled channel, and the covariant case by checking that the optimal construction is already covariant.

\subsection{Costs and implementations}

A unitary channel has a cost that is either zero or infinite.

\begin{proposition}\label{prop:kraus}
Let $\mathcal U(\rho)=U\rho U^\dagger$ be a unitary channel. Then $C(\mathcal U)=0$ if $\mathcal U\in\DB$, and $C(\mathcal U)=\infty$ otherwise. More generally, a GP channel has finite cost if and only if $\supp\tchoi(\Ecal)=\supp\tchoi(\Ecal)^R$.
\end{proposition}

\begin{proof}
If a dilation uses a battery with finite $\Lambda$, the inequalities~\eqref{eq:walls} give $\supp G=\supp\tchoi(\Ecal)$. For a unitary channel $\tchoi(\mathcal U)$ has rank one, so $G$ is a positive multiple of it, and $G=G^R$ forces $\tchoi(\mathcal U)=\tchoi(\mathcal U)^R$. A unitary channel of finite cost is therefore detailed balanced, and its cost is zero. By Theorem~\ref{thm:main} the cost of a GP channel is $\delta_{\max}$, which is finite if and only if the support of $\tchoi(\Ecal)$ is contained in that of its reverse, and applying the involution $R$ shows that the two supports then coincide.
\end{proof}

Related obstructions appear when coherence is the resource, where some GP operations cannot be implemented by thermal operations aided by any finite amount of it~\cite{tajima25a}.

Mixing a Gibbs-preserving unitary channel of infinite cost with its physical reverse makes the cost finite. The mixing probabilities bound it, and the same bound holds for every GP channel.

\begin{proposition}\label{prop:coin}
Let $\Phi\in\GP$ and $0<\epsilon<\tfrac12$, and let $\Ecal=(1-\epsilon)\Phi+\epsilon\,\Phi^\Theta$. Then $\delta_{\max}(\Ecal)\le\log\frac{1-\epsilon}\epsilon$, with equality whenever $\supp\tchoi(\Phi)\not\subseteq\supp\tchoi(\Phi^\Theta)$. In that case the optimal dilation of Proposition~\ref{prop:achiev} has branches $\Kcal_0=\Phi$ and $\Kcal_1=\Phi^\Theta$.
\end{proposition}

\begin{proof}
Write $Y=\tchoi(\Phi)$, so that $\tchoi(\Phi^\Theta)=Y^R$. Since $R$ is linear and an involution, $\tchoi(\Ecal)^R=(1-\epsilon)Y^R+\epsilon Y$, and
\begin{equation}
  \frac{1-\epsilon}\epsilon\,\tchoi(\Ecal)^R-\tchoi(\Ecal)=\Big(\frac{(1-\epsilon)^2}\epsilon-\epsilon\Big)Y^R\ge0,
\end{equation}
which is the bound. If $\supp Y\not\subseteq\supp Y^R$, then $\ker Y^R\not\subseteq\ker Y$, so some vector $v$ satisfies $Y^{R}v=0$ and $\bra vY\ket v>0$. For it,
\begin{equation}
  \bra v\tchoi(\Ecal)\ket v=(1-\epsilon)\bra vY\ket v,\qquad \bra v\tchoi(\Ecal)^R\ket v=\epsilon\bra vY\ket v,
\end{equation}
so no smaller constant works. With $L=\log\frac{1-\epsilon}\epsilon$ the battery ratios are $r_0=2(1-\epsilon)$ and $r_1=2\epsilon$, and Eq.~\eqref{eq:X} gives $X=Y/2$.
\end{proof}

A flip battery acts as a coin that selects $\Phi$ or its physical reverse. With probability $1-\epsilon$ it selects $\Phi$, and with probability $\epsilon$ it selects $\Phi^\Theta$ and flips the other way. Suppose that for an input on the system and reference and a joint measurement, an outcome occurs with probability $a>0$ under $\Phi$ and zero under $\Phi^\Theta$. Its probability in the mixture is $(1-\epsilon)a$. Reversing the mixture swaps the branch weights, so the same outcome now has probability $\epsilon a$. Their ratio is $(1-\epsilon)/\epsilon$. For a GP channel no input gives a larger ratio than the purified Gibbs state (\emph{Other inputs} in App.~\ref{app:productscores}), so by Theorem~\ref{thm:main} the battery must supply at least these odds. The coin therefore has the minimum bias.

On GP channels the cost is additive.

\begin{proposition}\label{prop:additive}
For GP channels $\Ecal_1$ and $\Ecal_2$, each with its own Gibbs state and admissible time reversal,
\begin{equation}
  C(\Ecal_1\otimes\Ecal_2)=C(\Ecal_1)+C(\Ecal_2),
\end{equation}
and in particular $C(\Ecal^{\otimes n})=n\,C(\Ecal)$.
\end{proposition}

\begin{proof}
The Choi state of $\Ecal_1\otimes\Ecal_2$ at $\Gamma_1\otimes\Gamma_2$ is $\Ch_{\Gamma_1}(\Ecal_1)\otimes\Ch_{\Gamma_2}(\Ecal_2)$, up to a reordering of tensor factors, and the reversal for $\Theta_1\otimes\Theta_2$ factorises. The max-relative entropy is additive on tensor products, because the extremal eigenvalue of a tensor product of positive operators is the product of the extremal eigenvalues. Theorem~\ref{thm:main} applied to each side completes the proof.
\end{proof}

\paragraph{Onsager--Casimir pairs.} For GP channels $\Ecal_\pm$ at fields $\pm B$, adjoin a classical field register $Q$ that selects the field, is read but never changed, and is flipped by time reversal. The doubled channel on $S\otimes Q$ is
\begin{equation}
  \tilde\Ecal=\Ecal_+\otimes\mathcal P_\uparrow+\Ecal_-\otimes\mathcal P_\downarrow,\qquad \mathcal P_b(\tau)=\bra b\tau\ket b\,\ket b\!\bra b,
\end{equation}
where $\mathcal P_b$ reads the register in the basis $\{\ket\uparrow,\ket\downarrow\}$ of field values, with Gibbs state $\Gamma\otimes\id/2$ and time reversal $\Theta\otimes\sigma_xK$, in which $\sigma_x$ exchanges the two field values.

\begin{proposition}\label{prop:onsager}
The doubled channel is detailed balanced if and only if $\Ecal_+=\Ecal_-^\Theta$, that is, if and only if the pair satisfies Onsager--Casimir symmetry; for classical channels whose levels are fixed by time reversal, $\gamma_nP_{B}(m|n)=\gamma_mP_{-B}(n|m)$. To implement the doubled channel on $S\otimes Q$, we apply one detailed-balanced channel on $S\otimes Q\otimes A$ and discard the battery $A$. The least qubit bias is
\begin{equation}
  \delta_{\max}(\tilde\Ecal)=\max\Big\{\Dmax\big(\tchoi(\Ecal_+)\big\|\tchoi(\Ecal_-)^R\big),\ \Dmax\big(\tchoi(\Ecal_-)^R\big\|\tchoi(\Ecal_+)\big)\Big\},
\end{equation}
attained by one degenerate qubit, and it reduces to $\delta_{\max}(\Ecal)$ when $\Ecal_+=\Ecal_-=\Ecal$.
\end{proposition}

\begin{proof}
The doubled channel is Gibbs preserving for $\Gamma\otimes\id/2$ when both $\Ecal_\pm$ are. Its Choi state $Y_{SQ}=\Ch_{\Gamma\otimes(\id/2)}(\tilde\Ecal)$ is block diagonal in the register, and the reversal for $\Theta\otimes\sigma_xK$ applies the reversal of $S$ within each block and exchanges the blocks:
\begin{equation}
  Y_{SQ}=\tfrac12\bigoplus_b\tchoi(\Ecal_b),\qquad Y_{SQ}^R=\tfrac12\bigoplus_b\tchoi(\Ecal_{-b})^R .
\end{equation}
Detailed balance is therefore $\tchoi(\Ecal_+)=\tchoi(\Ecal_-)^R$. The max-relative entropy of block-diagonal operators is the maximum over the blocks, and applying the involution $R$ to the second block gives the formula above. Theorem~\ref{thm:main} for $\tilde\Ecal$ completes the proof.
\end{proof}

\paragraph{Covariant implementations.} Thermal operations are covariant under time translations, so they cannot create coherence between energy levels~\cite{lostaglio15,lostaglio15b,cwiklinski15}. Detailed-balanced channels need not be covariant (the even mixture $\tfrac12(\Phi+\Phi^\Theta)$ of App.~\ref{sec:spiral} is detailed balanced and not covariant), and one may ask whether requiring covariant dynamics changes the cost. For a covariant GP target it does not.

\begin{proposition}\label{prop:covfree}
Let $\Ecal$ be Gibbs preserving and covariant, $\Ecal\circ\mathcal U_t=\mathcal U_t\circ\Ecal$ with $\mathcal U_t=\mathrm{Ad}_{e^{-iHt}}$. The least bias of a degenerate qubit battery with a covariant detailed-balanced dilation of $\Ecal$ is still $\delta_{\max}(\Ecal)$, attained by the same degenerate qubit. Moreover, covariant dynamics with a battery state commuting with the battery Hamiltonian can only produce covariant channels.
\end{proposition}

\begin{proof}
\emph{The same cost.} At zero bias the target itself is detailed balanced, so $\Mcal=\Ecal\otimes\mathrm{id}_A$ gives a covariant dilation. For positive optimal bias, covariance of $\Ecal$ implies covariance of its KMS dual because the Gibbs weights commute with $H$. Conjugation by $\Theta$ sends $\mathcal U_t$ to $\mathcal U_{-t}$, so $\Ecal^\Theta$ is covariant as well. Both branch maps in Proposition~\ref{prop:achiev} are linear combinations of these covariant maps. The battery has a vanishing Hamiltonian, so measuring and flipping it commutes with time translations, and the dilation $\Mcal$ is covariant.

\emph{Only covariant channels.} Let $\Mcal$ be covariant for $H\otimes\id+\id\otimes H_A$ and let $[\omega_A,H_A]=0$. Since $\omega_A$ is invariant under $e^{-iH_At}$, and the battery unitary disappears inside the partial trace,
\begin{equation}
  \tr_A\big[\Mcal\big(e^{-iHt}\rho\,e^{iHt}\otimes\omega_A\big)\big]=e^{-iHt}\,\tr_A\big[\Mcal(\rho\otimes\omega_A)\big]\,e^{iHt} .
\end{equation}
\end{proof}

With detailed-balanced dynamics as the free objects, covariance is therefore never charged. A covariant GP target costs the same with or without the covariance requirement, and a noncovariant GP target costs $\delta_{\max}$ under detailed balance alone, because detailed-balanced dynamics can supply the phase reference itself. Energy coherence becomes a resource only when the free objects are restricted to covariant detailed-balanced dynamics. A noncovariant target then needs it in the battery. A degenerate qubit battery has no energy coherence, so with it every noncovariant target has infinite cost. More precisely, by Lemma~17 and Prop.~18 of Ref.~\cite{marvian14b}, applied to the closure of the time translations in the unitary group, which is a compact abelian group, the battery needs coherence in every mode of asymmetry that the target has.

\subsection{Scores of a test and its reverse}\label{app:productscores}

To obtain Eq.~\eqref{eq:scoreratio} from Eq.~\eqref{eq:testratio}, put $Y=\tchoi(\Ecal)$. For operators $O$ on the output and $W$ on the reference, expanding $\ket{\Psi_\Gamma}$ in the energy basis gives
\begin{equation}
  \tr\big[(O\otimes W)\,Y\big]=\tr\big[O\,\Ecal\big(\Gamma^{1/2}W^T\Gamma^{1/2}\big)\big],
\end{equation}
with the transpose taken in the basis of the purification. Writing $B_\rho\coloneqq\Gamma^{-1/2}\rho\,\Gamma^{-1/2}$, the choice $T=O\otimes B_\rho^T$ therefore gives $\tr[TY]=s$. For the reverse, $R$ is conjugation by the unitary $\mathcal V\F$ and an involution, so it can be moved from the Choi state onto the test, $\tr[TY^R]=\tr[R(T)\,Y]$. The swap exchanges the two factors of $T$, and $\mathcal V=V\otimes\overline{V}$ conjugates them. Since $V\,\overline{X}\,V^\dagger=\Theta X\Theta^{-1}$ for every $X$, and $\overline{X}=X^T$ for the Hermitian $X=O,B_\rho$,
\begin{equation}
  R(T)=\big(\Theta B_\rho\Theta^{-1}\big)\otimes\big(\Theta O\Theta^{-1}\big)^T=\tilde O\otimes B_{\tilde\rho}^{\,T},
\end{equation}
where the second equality uses $\Theta\Gamma\Theta^{-1}=\Gamma$. The trace identity applied to the reversed test then gives $\tr[TY^R]=\tr[\tilde O\,\Ecal(\tilde\rho)]=\tilde s$, and the two-sided bound becomes Eq.~\eqref{eq:scoreratio}.

The following example shows that attaining the largest ratio can require a reference. At $\Gamma=\id/2$ and $\Theta=K$, consider the equal mixture of the rotation $U=e^{-i\pi\sigma_y/4}$ with the completely depolarising channel. The Choi states of the channel and its physical reverse are
\begin{equation}
  \tfrac18\id+\tfrac12P,\qquad \tfrac18\id+\tfrac12Q,
\end{equation}
with $P$ and $Q$ the projectors on the maximally entangled vectors of $U$ and $U^T$. These vectors are orthogonal: $U$ is real, so their overlap is $\tfrac12\tr(U^\dagger U^T)=\tfrac12\tr(U^{-2})=\tfrac12\tr(i\sigma_y)=0$. Since rescaling $T$ leaves the ratio unchanged, we can take $\tr T=1$. The numerator is at most $5/8$ and the denominator at least $1/8$. The test $T=P$ attains both bounds and hence the maximum ratio $5$. A product test of unit trace has overlap $\tr(TP)\le\tfrac12$, so its ratio is at most
\begin{equation}
  \frac{\tfrac18+\tfrac12\tr(TP)}{\tfrac18+\tfrac12\tr(TQ)}\le\frac{\tfrac18+\tfrac14}{\tfrac18}=3 .
\end{equation}
We attain this bound by preparing $\ket{0}$ and testing for $U\ket{0}$. Since $U\ket{0}$ and $U^T\ket{0}$ are orthogonal, this outcome has probability $3/4$ for the channel and $1/4$ for its physical reverse. The bound also holds for any sum of positive product operators $T$, since the inequality $\tr[TY]\le 3\tr[TY^R]$ is preserved under addition.

We now extend the battery bound in Eq.~\eqref{eq:scoreratio} to tasks made of several tests. A \emph{task} $\mathcal T$ is a family of tests $(\rho_x,O_x)$, and its accuracy is the worst score, $F_{\mathcal T}(\Ecal)=\min_x\tr[O_x\Ecal(\rho_x)]$. For finite $\Lambda$, taking minima in Eq.~\eqref{eq:scoreratio} gives
\begin{equation}\label{eq:taskratio}
  e^{-\Lambda}F_{\mathcal T^{\rm rev}}(\Ecal)\le F_{\mathcal T}(\Ecal)\le e^{\Lambda}F_{\mathcal T^{\rm rev}}(\Ecal),
\end{equation}
where $\mathcal T^{\rm rev}$ collects the reversed tests. The reversed accuracy of any channel is at most $e^{-\kappa_{\mathcal T}}$, where $\kappa_{\mathcal T}$ is the reverse entropy of Ref.~\cite{chiribella22}, the negative logarithm of the largest reversed accuracy over all channels. Conjugating channels by $\Theta$ shows that this maximum is the same with or without $\Theta$. Hence every detailed-balanced dilation that achieves positive accuracy $F_{\mathcal T}$ satisfies
\begin{equation}\label{eq:accuracy}
  \Lambda\;\ge\;\kappa_{\mathcal T}+\log F_{\mathcal T}(\Ecal).
\end{equation}
Ref.~\cite{chiribella22} bounds accuracy in terms of the number of clean qubits supplied under GP operations. Under detailed-balanced dynamics the bound takes the same form in terms of the implementing battery's projective distance $\Lambda$, measured in nats. When both task accuracies are positive, Eq.~\eqref{eq:taskratio} also bounds their log-ratio,
\begin{equation}
  \Lambda\ge\big\lvert\log F_{\mathcal T}(\Ecal)-\log F_{\mathcal T^{\rm rev}}(\Ecal)\big\rvert,
\end{equation}
and this two-sided form can be strictly stronger. For the motor's task of stepping forward from every position, a backward shift performs the reversed task perfectly, so $\kappa_{\mathcal T}=0$ and Eq.~\eqref{eq:accuracy} gives only $\Lambda\ge\log p$, while the two-sided form gives $\Lambda\ge\log(p/q)$. On a ring of $N\ge3$ sites the two accuracies satisfy $F_{\mathcal T}+F_{\mathcal T^{\rm rev}}\le1$, so every channel implemented with a battery at distance $\Lambda$ has $F_{\mathcal T}\le1/(1+e^{-\Lambda})$.

\paragraph{Other inputs.} We have taken the purified Gibbs state as the input of the joint measurements. For a GP channel, no other joint input of the system and a reference gives a larger ratio between the probabilities of an outcome for $\Ecal$ and for $\Ecal^\Theta$. Since the purified Gibbs state has full Schmidt rank, every other pure input is obtained from it by an operator on the reference, which preserves the inequality $\tchoi(\Ecal)\le e^{\lambda}\,\tchoi(\Ecal)^R$, and mixed inputs follow by convexity. Hence $\delta_{\max}(\Ecal)$ is also the channel max-relative entropy between $\Ecal$ and $\Ecal^\Theta$~\cite{gour21}.

\subsection{Composition of detailed-balanced channels}\label{sec:composition}

Applying two detailed-balanced channels one after the other can break detailed balance, because the order of application can itself distinguish the process from its reverse. Since the adjoint reverses the order of the factors, the KMS dual of $\Ecal_1\circ\Ecal_2$ is $\hat\Ecal_2\circ\hat\Ecal_1$ (App.~\ref{sec:tworeversals}). Conjugating by $\Theta$ keeps this order, giving $(\Ecal_1\circ\Ecal_2)^\Theta=\Ecal_2^\Theta\circ\Ecal_1^\Theta$. When both channels obey detailed balance,
\begin{equation}\label{eq:compflip}
  (\Ecal_1\circ\Ecal_2)^\Theta=\Ecal_2\circ\Ecal_1,
\end{equation}
so the difference between a composition and its reverse is the commutator. For classical channels this is familiar from Markov-chain Monte Carlo, where applying reversible updates in a fixed order preserves their common stationary distribution but can break reversibility~\cite{liu95,manousiouthakis99}.

\begin{proposition}\label{prop:nocompose}
For $\Ecal_1,\Ecal_2\in\DB$, $\Ecal_1\circ\Ecal_2\in\DB$ if and only if $[\Ecal_1,\Ecal_2]=0$. Consequently, whenever $\DB$ contains two channels that do not commute, as it does already for three classical levels, no functional that vanishes on $\DB$ and nowhere else is monotone under composition with detailed-balanced channels.
\end{proposition}

\begin{proof}
By Eq.~\eqref{eq:compflip}, $\Ecal_1\circ\Ecal_2$ equals its reverse if and only if $\Ecal_1\circ\Ecal_2=\Ecal_2\circ\Ecal_1$. For the second statement, let $\delta$ vanish on $\DB$ and nowhere else, and take $\Ecal_1,\Ecal_2\in\DB$ that do not commute. Then $\delta(\Ecal_2)=0$ while $\delta(\Ecal_1\circ\Ecal_2)\ne0$. If it is positive, $\delta$ increases under composition with the detailed-balanced channel $\Ecal_1$; if it is negative, composing $\Ecal_1\circ\Ecal_2$ further with the channel that replaces every input by $\Gamma$, which is detailed balanced, returns $\delta$ to $0$, again an increase.
\end{proof}

A classical example at infinite temperature is the pair of transpositions $(0\,1)$ and $(1\,2)$ on three levels. Both are symmetric permutations and hence detailed balanced, while their product is a cyclic permutation, which is not. The cost is zero for each transposition and infinite for their product, so it is not monotone under composition. By Proposition~\ref{prop:nocompose}, every power of a detailed-balanced channel is detailed balanced. In a quantum Markov semigroup, if $\Ecal_s$ and $\Ecal_t$ both obey detailed balance, so does $\Ecal_{s+t}$, since $\Ecal_s$ and $\Ecal_t$ commute. The obstruction concerns composing different detailed-balanced dynamics, which is why our model allows a single joint channel.

If we compare channels through their Choi states instead of composing them, the cost of a GP channel is the logarithm of a known resource measure, the projective robustness~\cite{regula22a,regula22}, which determines which of these states can be converted into which others by probabilistic maps (App.~\ref{app:complete}).

\section{Projective robustness and conversions of Choi states}\label{app:complete}

The cost of a GP channel is the logarithm of the projective robustness of its Choi state, with the Choi states of detailed-balanced channels as the free states. For a set $\mathcal F$ of free states, the projective robustness $\Omega_{\mathcal F}(\rho)$ is the smallest factor $\nu$ for which a free state, after rescaling, fits between $\rho$ and $\nu\rho$~\cite{regula22a,regula22},
\begin{equation}
  \Omega_{\mathcal F}(\rho)=\inf\big\{\nu:\ \rho\le G'\le\nu\rho,\ G'\in\mathrm{cone}(\mathcal F)\big\}.
\end{equation}
The battery's distance from equilibrium already has this form, $\Lambda(\omega_A\|\Gamma_A)=\log\Omega_{\{\Gamma_A\}}(\omega_A)$, with the Gibbs state as the only free state.

\emph{The cost bounds the robustness.} For a channel $\Ecal$, take $Y=\tchoi(\Ecal)$, and let $G$ be the Choi state of the channel obtained with the battery at equilibrium, which is detailed balanced. For finite $\Lambda$, Eq.~\eqref{eq:walls} with the tightest $\ell_\pm$ gives
\begin{equation}
  Y\le e^{\ell_+}G\le e^\Lambda Y,
\end{equation}
so $e^{\ell_+}G$ is a scaled free state between $Y$ and $e^\Lambda Y$. Thus $\log\Omega_{\DB}(Y)\le C(\Ecal)$ for every channel.

\emph{The robustness bounds the time asymmetry.} Conversely, let $Y\le G'\le\nu Y$ for a scaled free state $G'$. Reversing the upper bound and using $G'=G'^R$ gives
\begin{equation}
  Y\le G'=G'^R\le\nu Y^R,
\end{equation}
so $\delta_{\max}(\Ecal)\le\log\Omega_{\DB}(Y)$. For a GP channel, Theorem~\ref{thm:main} gives $C(\Ecal)=\delta_{\max}(\Ecal)$, and the two bounds give
\begin{equation}\label{eq:robustness}
  C(\Ecal)=\log\Omega_{\DB}\big(\tchoi(\Ecal)\big).
\end{equation}

The cost therefore determines which Choi states can be converted into which others by probabilistic maps that preserve the free cone. Consider the Choi states at $\Gamma$ of two GP channels $\Ecal$ and $\Ecal'$ on the same system, with the same time reversal. The allowed maps here are completely positive, trace non-increasing maps on states that send each free Choi state to a nonnegative multiple of a free Choi state. We say that a conversion is possible if the target is in the closure of the normalised outputs on the source, as in Eq.~(3) of Ref.~\cite{regula22a}. Each such output has positive success probability, which may tend to zero along a sequence of maps.

The free set is affine, since it consists of the density operators $G$ with $G=G^R$ and $\tr_{\rm out}G=\Gamma$. The criterion for affine free sets in Ref.~\cite[Thm.~5 and Eq.~(47)]{regula22a} applies whenever the target has finite generalised robustness. By Eq.~(6) of that reference, it suffices that some finite multiple of a free state dominate the target. The channel that replaces every input by $\Gamma$ has the full-rank free Choi state $\Gamma\otimes\Gamma$, so this condition holds for every target here. The criterion compares the projective robustnesses of the two states. By Eq.~\eqref{eq:robustness}, the conversion from $\tchoi(\Ecal)$ to $\tchoi(\Ecal')$ is therefore possible if and only if $C(\Ecal)\ge C(\Ecal')$. A map acting on Choi states in this way need not be a physically realisable transformation of channels.

\section{Exponentially small error}\label{app:exponent}

We bound the cost $C_{\epsilon_n}(\Phi^{\otimes n})$ of Eq.~\eqref{eq:smoothcost} when the error tolerance decreases exponentially with $n$.

At fixed $n$, the cost approaches the exact cost $C(\Phi^{\otimes n})$ as $\epsilon\to0^+$. To see this, fix a finite bias budget $L$. For every approximating channel $\Ecal'$ of cost at most $L$, Proposition~\ref{prop:converse} gives $\delta_{\max}(\Ecal')\le C(\Ecal')\le L$, so its Gibbs-weighted Choi state $Y=\Ch_{\Gamma^{\otimes n}}(\Ecal')$ satisfies $Y\le e^L Y^R$. Diamond-norm convergence implies trace-norm convergence of these states, so the same inequality holds at the limit. By Theorem~\ref{thm:main} and Proposition~\ref{prop:additive} the target satisfies it only for $L\ge n\,C(\Phi)$, and the exact implementation is itself allowed at every tolerance.

\begin{proposition}\label{prop:exponent}
Let $\Phi\in\GP$ not be detailed balanced, with the time reversal $\Theta^{\otimes n}$ on $n$ copies, and let $D=D\big(\tchoi(\Phi)\|\tchoi(\Phi)^R\big)\in(0,\infty]$. For $r>0$ and $\epsilon_n=e^{-nr}$,
\begin{equation}
  \min\{r,D\}\le\liminf_{n\to\infty}\tfrac1n C_{\epsilon_n}(\Phi^{\otimes n})\le\limsup_{n\to\infty}\tfrac1n C_{\epsilon_n}(\Phi^{\otimes n})\le\min\{r,\delta_{\max}(\Phi)\}.
\end{equation}
In particular the rate is exactly $r$ for every $r\le D$.
\end{proposition}

\begin{proof}
Write $Y_n=\tchoi(\Phi)^{\otimes n}$ for the Choi state of the product channel at $\Gamma^{\otimes n}$. The reversal factorises over copies, as in Proposition~\ref{prop:additive}, so $Y_n^R=\big(\tchoi(\Phi)^R\big)^{\otimes n}$.

\emph{A test against a cheap channel.} Let $\Ecal'$ be within $\tfrac12\|\cdot\|_\diamond$-distance $\epsilon$ of $\Phi^{\otimes n}$ and have total cost at most $L$, and write $Y'=\Ch_{\Gamma^{\otimes n}}(\Ecal')$. The Choi state is the output on a normalised input, and $R$ is a unitary conjugation, so
\begin{equation}
  \tfrac12\|Y'-Y_n\|_1\le\epsilon,\qquad \tfrac12\big\|(Y')^R-Y_n^R\big\|_1\le\epsilon .
\end{equation}
Proposition~\ref{prop:converse} holds for every target, so $\delta_{\max}(\Ecal')\le C(\Ecal')\le L$, that is, $Y'\le e^L(Y')^R$. For every $0\le T\le\id$ these three facts give
\begin{equation}
  \tr TY_n-\epsilon\le\tr TY'\le e^L\tr T(Y')^R\le e^L\big(\tr TY_n^R+\epsilon\big),
\end{equation}
that is,
\begin{equation}\label{eq:expconv}
  (1+e^L)\,\epsilon\;\ge\;\tr TY_n-e^L\,\tr TY_n^R .
\end{equation}

\emph{Lower bound.} Fix $0<r'<\min\{r,D\}$ and $\eta>0$ with $r'+\eta<D$. By the direct part of quantum Stein's lemma~\cite{hiai91} there are tests $T_n$ with
\begin{equation}
  \tr T_nY_n\ge\tfrac12,\qquad \tr T_nY_n^R\le e^{-n(r'+\eta)}
\end{equation}
for all large $n$. For $D=\infty$, take $T_n=\id-(\id-P_{\ker})^{\otimes n}$, with $P_{\ker}$ the projector onto the kernel of $\tchoi(\Phi)^R$. With $L=nr'$ and $\epsilon=e^{-nr}$, the two sides of Eq.~\eqref{eq:expconv} satisfy
\begin{equation}
  \big(1+e^{nr'}\big)\,e^{-nr}\le2e^{-n(r-r')}\to0,\qquad \tr T_nY_n-e^{nr'}\tr T_nY_n^R\ge\tfrac12-e^{-n\eta}\to\tfrac12 .
\end{equation}
So for large $n$ no channel within distance $\epsilon_n$ has cost at most $nr'$, and $\liminf_n\frac1nC_{\epsilon_n}\ge r'$ for every $r'<\min\{r,D\}$.

\emph{Upper bound.} Taking $\Ecal'=\Phi^{\otimes n}$, which is Gibbs preserving with cost $n\,\delta_{\max}(\Phi)$ (Proposition~\ref{prop:additive}), gives the bound $\delta_{\max}(\Phi)$ per copy. For the bound $r$, take $n>(\log2)/r$, so that $\epsilon_n<\tfrac12$, and the mixture
\begin{equation}
  \Ecal'_n=(1-\epsilon_n)\Phi^{\otimes n}+\epsilon_n(\Phi^\Theta)^{\otimes n}.
\end{equation}
It is Gibbs preserving, and its distance from the target is
\begin{equation}
  \tfrac12\big\|\Ecal'_n-\Phi^{\otimes n}\big\|_\diamond=\epsilon_n\cdot\tfrac12\big\|\Phi^{\otimes n}-(\Phi^\Theta)^{\otimes n}\big\|_\diamond\le\epsilon_n .
\end{equation}
By Proposition~\ref{prop:coin} and Theorem~\ref{thm:main} it costs at most $\log\frac{1-\epsilon_n}{\epsilon_n}\le nr$.
\end{proof}

For a quantum Markov semigroup with invariant state $\Gamma$ and $\Theta^{2}=\id$, let $D(t)$ denote the relative entropy of the forward and reversed Choi states at time $t$. Its right derivative at $t=0$, when it exists, gives an entropy production rate~\cite{bolanos-servin13,fagnola15}.

If $D<\delta_{\max}(\Phi)$, the bounds differ for every $r>D$. For the motor of Sec.~\ref{sec:motor} we can compute the limit throughout this range.

\begin{proposition}\label{prop:motorrate}
For the motor, the error exponent is paid in full only up to the mean entropy production. More precisely, let $\Phi$ be the motor channel of Sec.~\ref{sec:motor}, with $N\ge3$ and $p>q>0$, let $\sigma$ be its entropy production per use, a random variable equal to $\log\frac pq$, $-\log\frac pq$ and $0$ with probabilities $p$, $q$ and $1-p-q$, and let
\begin{equation}
  I(x)=\sup_{u\in\mathbb R}\big[ux-\log\langle e^{u\sigma}\rangle\big]
\end{equation}
be its rate function. For every $r>0$ the limit of $\tfrac1nC_{e^{-nr}}(\Phi^{\otimes n})$ exists and equals
\begin{equation}\label{eq:motorrate}
  \lim_{n\to\infty}\tfrac1nC_{e^{-nr}}(\Phi^{\otimes n})=
  \begin{cases}
    r, & r\le D,\\[2pt]
    \text{the unique }c\in(D,\delta_{\max})\text{ with }c+I(c)=r, & D<r<\log\frac1q,\\[2pt]
    \delta_{\max}, & r\ge\log\frac1q,
  \end{cases}
\end{equation}
where $D=(p-q)\log\frac pq$ and $\delta_{\max}=\log\frac pq$.
\end{proposition}

Since $I(c)>0$ for $c>D$, the motor's cost per copy falls below $r$ for every $r>D$ (Fig.~\ref{fig:rate}). The optimal approximation compares each sequence of steps with its reverse. For a total budget $L$, it leaves both probabilities unchanged when their log-ratio has absolute value at most $L$. Otherwise it transfers probability from the more likely sequence to its reverse until their odds are $e^L$ to one.

\begin{proof}
The proof computes the least error at each cost exactly, for every $n$, and then takes the limit with Cram\'er's theorem.

\emph{The decomposition.} Let $\Phi_+$, $\Phi_-$ and $\Phi_0$ be the classical channels that dephase in the position basis and send level $j$ to $j+1$, $j-1$ and $j$, respectively, modulo $N$, so that
\begin{equation}
  \Phi=p\,\Phi_++q\,\Phi_-+(1-p-q)\,\Phi_0 .
\end{equation}
Each of them preserves the uniform Gibbs state, and reversal implements the inverse permutation on the labels, so $\tchoi(\Phi_+)^R=\tchoi(\Phi_-)$ and $\tchoi(\Phi_0)^R=\tchoi(\Phi_0)$. In (output, reference) order, their diagonal Choi states have supports $(j+1,j)$, $(j-1,j)$ and $(j,j)$, respectively, and these sets are disjoint for $N\ge3$. For $n$ copies, label a word $s\in\{+,-,0\}^n$, let $\Phi_s$ be the corresponding product channel, $w_s$ the product of the letter probabilities, and $\bar s$ the word with $+$ and $-$ exchanged. Then
\begin{equation}
  Y_n=\sum_sw_s\,P_s,\qquad Y_n^R=\sum_sw_{\bar s}\,P_s,
\end{equation}
where the Choi states $P_s=\Ch_{\Gamma^{\otimes n}}(\Phi_s)$ have pairwise orthogonal supports. For every word with $w_s>0$, its log-odds $\Sigma(s)=\log(w_s/w_{\bar s})$ are the sum of the entropy productions of its letters. For a Hermitian operator $X$, write $X_+\coloneqq(\lvert X\rvert+X)/2$ for its positive part. For $k\ge1$ define
\begin{equation}\label{eq:hockey}
  E_k\coloneqq\tr\big[(Y_n-kY_n^R)_+\big]=\sum_s(w_s-kw_{\bar s})_+=\big\langle(1-ke^{-\Sigma_n})_+\big\rangle,
\end{equation}
where $\Sigma_n$ is a sum of $n$ independent copies of $\sigma$ and the average is over the forward process.

\emph{The least error at a given cost.} For $L\ge0$ let $\epsilon_n(L)$ be the least $\tfrac12\|\cdot\|_\diamond$-distance from $\Phi^{\otimes n}$ of a channel of cost at most $L$. We show
\begin{equation}\label{eq:clipexact}
  \epsilon_n(L)=\frac{E_{e^L}}{1+e^L}.
\end{equation}
The lower bound is Eq.~\eqref{eq:expconv} with $T$ the projector onto the positive eigenspace of $Y_n-e^LY_n^R$, and it holds for every channel. For the upper bound, put $k=e^L$ and change the weights of every pair $\{s,\bar s\}$ with $w_s>kw_{\bar s}$ to
\begin{equation}
  w'_s=\frac{k(w_s+w_{\bar s})}{1+k},\qquad w'_{\bar s}=\frac{w_s+w_{\bar s}}{1+k},
\end{equation}
leaving every other weight unchanged. Such a pair has $s\ne\bar s$, since $w_s=w_{\bar s}$ when $s=\bar s$, and no pair violates the budget in both directions. The weights $w'$ are again a probability distribution, so $\Phi'=\sum_sw'_s\Phi_s$ is a mixture of classical channels that permute the level labels and is Gibbs preserving. Its Choi state and its reverse are $\sum_sw'_sP_s$ and $\sum_sw'_{\bar s}P_s$, so
\begin{equation}
  \delta_{\max}(\Phi')=\max_{s:\,w'_s>0}\log\frac{w'_s}{w'_{\bar s}}\le L,
\end{equation}
and $\Phi'$ costs at most $L$ by Theorem~\ref{thm:main}. For every joint input state $\rho$, each output $(\Phi_s\otimes\mathrm{id}_{\rm ref})(\rho)$ is a state of trace norm one. On a changed pair both weights move by $(w_s-kw_{\bar s})/(1+k)$, so the triangle inequality in Eq.~\eqref{eq:diamonddistance} gives
\begin{equation}
  \tfrac12\|\Phi'-\Phi^{\otimes n}\|_\diamond\le\tfrac12\sum_s|w'_s-w_s|=\sum_s\frac{(w_s-kw_{\bar s})_+}{1+k}=\frac{E_k}{1+k}.
\end{equation}
This proves Eq.~\eqref{eq:clipexact}. Consequently, if $\epsilon_n(L)>\epsilon$ then $C_\epsilon(\Phi^{\otimes n})\ge L$, and if $\epsilon_n(L)\le\epsilon$ then $C_\epsilon(\Phi^{\otimes n})\le L$.

\emph{The exponent of the least error.} Set the total budget to $L=nc$, where $c$ is the budget per copy. Since $\Sigma_n\le n\delta_{\max}$, Eq.~\eqref{eq:hockey} vanishes at $k=e^{n\delta_{\max}}$, so $\epsilon_n(n\delta_{\max})=0$. For $0\le c<\delta_{\max}$ and $\eta>0$, Eq.~\eqref{eq:hockey} gives
\begin{equation}
  (1-e^{-n\eta})\Pr[\Sigma_n>n(c+\eta)]\;\le\;E_{e^{nc}}\;\le\;\Pr[\Sigma_n>nc].
\end{equation}
The mean of $\sigma$ is $D$, and we take three ranges of $c$ in turn.
\begin{itemize}
\item For $c<D$, both probabilities tend to $1$ by the law of large numbers, choosing $\eta<D-c$.
\item At $c=D$, the bound $E_{e^{nD}}\le1$ gives $\liminf_n-\tfrac1n\log\epsilon_n(nD)\ge D$. For $0<\eta<\delta_{\max}-D$, the lower bound gives $\limsup_n-\tfrac1n\log\epsilon_n(nD)\le D+I(D+\eta)$, which tends to $D$ as $\eta\to0$.
\item For $D<c<\delta_{\max}$, Cram\'er's theorem~\cite[Thm.~2.2.3]{dembo10} gives $\tfrac1n\log\Pr[\Sigma_n>nc]\to-I(c)$, since the rate function of a variable with finitely many values is continuous on the interval between its least and largest values.
\end{itemize}
Letting $\eta\to0$,
\begin{equation}
  -\tfrac1n\log\epsilon_n(nc)\;\to\;f(c)\coloneqq\begin{cases}c,&0\le c\le D,\\c+I(c),&D<c<\delta_{\max}.\end{cases}
\end{equation}
The rate function is convex, vanishes at the mean $D$ and is positive elsewhere, so $f$ is continuous and strictly increasing on $[0,\delta_{\max})$. As $c\to\delta_{\max}$ it tends to
\begin{equation}
  \delta_{\max}+I(\delta_{\max})=\log\frac pq-\log p=\log\frac1q,
\end{equation}
since at the largest value $I(\delta_{\max})=-\log\Pr[\sigma=\delta_{\max}]$.

\emph{The rate.} We take the two ranges of $r$ in turn.
\begin{itemize}
\item Let $r<\log\frac1q$ and let $c_*\in(0,\delta_{\max})$ solve $f(c_*)=r$. For $c<c_*$ we have $f(c)<r$, so $\epsilon_n(nc)>e^{-nr}$ for large $n$ and the cost is at least $nc$. For $c_*<c<\delta_{\max}$ we have $f(c)>r$, so $\epsilon_n(nc)\le e^{-nr}$ for large $n$ and the cost is at most $nc$. Hence the cost per copy tends to $c_*$, as claimed in the first two cases of Eq.~\eqref{eq:motorrate}.
\item For $r\ge\log\frac1q$ the exact channel gives the upper bound $\delta_{\max}$, and for every $c<\delta_{\max}$ we have $f(c)<\log\frac1q\le r$, which gives the lower bound $c$.
\end{itemize}
\end{proof}

The proof uses the motor only through the decomposition into channels whose Choi states have orthogonal supports and are permuted by the reversal $R$. The same argument therefore applies to every mixture of GP channels of that kind in which the reverse of each component occurs with positive weight, so that $\delta_{\max}$ is finite. In that case $\sigma$ is the log-odds of a component against its reverse, and $\log\frac1q$ is replaced by $\delta_{\max}+I(\delta_{\max})$.

\end{document}